\documentclass[onecolumn,secnumarabic,amsmath,amssymb,balancelastpage,nofootinbib]{article}

\usepackage[e]{esvect}
\usepackage{color}         
\usepackage{graphics}      
\usepackage{graphicx}      
\usepackage{epsf}          
\usepackage{bm}            

\usepackage{natbib}
\usepackage{amssymb}
\usepackage{amsmath, esint}
\usepackage{mathrsfs}
\usepackage{framed}
\usepackage{bigints} 
\usepackage{enumitem}
\usepackage{pifont}
\usepackage[capbesideposition={left,center},facing=yes,capbesidewidth=8cm,capbesidesep=quad]{floatrow} 
\usepackage{setspace} 

\usepackage[none]{hyphenat} 

\usepackage[colorlinks=true]{hyperref}  

\usepackage{scrextend}
\usepackage{graphicx}

\usepackage{afterpage}

\usepackage[]{mdframed}
\usepackage{tablefootnote} 
\makeatletter 
\AfterEndEnvironment{mdframed}{%
 \tfn@tablefootnoteprintout%
 \gdef\tfn@fnt{0}%
}
\makeatother 

\definecolor{darkred}{rgb}{0.6,0,0}
\definecolor{darkgreen}{rgb}{0,0.5,0}
\definecolor{darkblue}{rgb}{0,0,0.6}
\hypersetup{ colorlinks,
linkcolor=darkblue,
filecolor=darkgreen,
urlcolor=darkgreen,
citecolor=darkred }

\begin{document}

\sloppy 

\bibliographystyle{authordate1}

\title{\vspace*{-35 pt}\huge{The Process of Particle Localization in a Quantum Theory of Fields}}
\author{Charles T. Sebens\\Division of the Humanities and Social Sciences\\California Institute of Technology}
\date{arXiv - December 2, 2026}

\maketitle
\vspace*{-20 pt}
\begin{abstract}
In non-relativistic quantum mechanics, if you have a particle that is in a superposition of two far-separated locations and look for it at one location, its state appears to collapse.  To better understand the relation of particles to fields, we can ask how relativistic quantum field theory handles such particle position measurements, given that what you do in one region cannot alter the reduced density matrix state of a distant region (by the locality of the theory's unitary dynamics).  In quantum field theory, one can represent the quantum state as a wave functional over field configurations and examine the evolution of this wave functional to see how quantum fields give rise to particle-like behavior in experiments like the one just described.  For that setup, the wave functional's amplitude-squared that is peaked around field configurations with lumps at both locations.  Before measurement, the particle has pieces in two distant places.  When you look for the particle in one place, what happens to the distant piece?  Adopting the many-worlds interpretation, there is branching upon measurement but the physical state of the distant piece is unaffected (regardless of whether branching is viewed as local or global).  An alternative Bohmian approach would be to add a field, in a particular true configuration, that is guided by the wave functional.  Finding the particle at one location gives you information about the true field configuration far away, changing your probability distribution so that it is peaked at their being no lump in the field at the distant location.  Seeing how these two  interpretations handle particle position measurements is a step towards addressing the challenge for wave-functional-based approaches of explaining how particles emerge from what is fundamentally a theory of fields.
\end{abstract}

\newpage
\tableofcontents
\newpage

\section{\raggedright Introduction}

Detecting whether a quantum particle is in a given region might appear to have an instantaneous effect arbitrarily far away, collapsing the wave function everywhere and violating the relativistic principle of locality.  What is really going on?  Different interpretations of non-relativistic quantum particle mechanics tell different stories.  But, those stories are only provisional.  To better understand what is actually happening during such position measurements, we must move to the deeper physics of relativistic quantum field theory.

Ideally, one would begin from a formulation of quantum field theory that is clear about what exists (the ontology) and what rules govern the behavior of that stuff (the laws).  As things stand, we do not have a precisely-stated and widely-accepted formulation like that.

One barrier to arriving at such a formulation is that there are multiple options for achieving clarity on the laws and ontology of non-relativistic quantum mechanics that could potentially be extended to quantum field theory.  Here, let us restrict our attention to two of the leading options: the many-worlds interpretation and Bohmian mechanics.

A second barrier is that it is unclear how to represent quantum states in quantum field theory.  What replaces the single-particle or multi-particle wave functions from non-relativistic quantum mechanics?  One idea is to use particle wave functions for either a variable number of particles (Fock space) or an infinite number of particles (a Dirac sea).  Another idea is to use field wave functionals, quantum states that take as input classical field configurations (specifying the values of a field, like the electromagnetic or Dirac field, everywhere in space at a given time) instead of classical particle configurations (specifying the locations of all particles).  These two proposals disagree as to whether particles or fields are treated as more fundamental.\footnote{For discussion of the advantages and disadvantages of particle wave functions and field wave functionals in quantum field theory, see \citet[ch. 11]{durr2020}; \citet{fields}; \citet[sec.\ 6.5]{tumulka2022}.}  Rejecting this choice, one might maintain that quantum states can equally well be written as particle wave functions or field wave functionals (in which case one must work to solve the problems facing both proposals).  Alternatively, one might use particle wave functions for fermions and field wave functionals for bosons.

This project takes a step towards addressing a challenge facing the use of field wave functionals in quantum field theory: explaining how quantum fields can account for the particle-like behavior that we see in scenarios like position measurements.  The classical field states that are superposed in a wave functional are states where particles are spread-out.  How do the particles go from being widely spread-out to well-localized when you look for them? This challenge is presented in \citet[sec.\ 5.2]{fields} and arises, for example, when you ask what wave functionals are doing during Stern-Gerlach spin measurements \citep{spinmeasurement}, which are ultimately measurements of position.\footnote{This paper is about the process by which particles enter more localized states upon measurement, but it is not aimed at addressing the no-go theorems for particle localizability discussed in, e.g., \citet{malament1996, halvorson2002}.} 

The story about position measurements in quantum field theory will take some time to tell, but here is a quick preview of what is to come.  Suppose that we begin with a wave functional describing a particle that is equally likely to be found in two distant regions---the left or the right.  We can then ask what happens when you look for the particle on the left.  By the locality of the unitary dynamics of quantum field theory, the measurement on the left cannot change the reduced density matrix state of the region on the right.

Taking a Bohmian approach, one can add an actual field that is guided by the wave functional.  The probability distribution that you initially ought to assign over field configurations is widely spread, but peaked at field configurations with small lumps in both regions.  If you look for the particle on the left and find it, you should update your probability distribution so that it is peaked at there being a big lump on the left and no lump on the right.  Because of the non-locality of the guidance equation, if the particle is found on the left it will not subsequently be found on the right.

Taking a many-worlds approach, there is only the wave functional.  There are two ways to describe the evolution of this wave functional in terms of branching worlds.  On the view that branching is local, looking for the particle on the left yields branching there (into branches where the particle is either found or not), but does not cause any immediate branching on the right.  On the view that branching is global, the measurement leaves you with two global branches: one branch described by a part of the wave functional that is peaked at field configurations with a big lump on the left and no lump on the right, and another branch peaked at field configurations with no lump on the left and a big lump on the right.

The analysis presented in this paper is relevant to three related goals:  (1) figuring out whether quantum states should be represented as field wave functionals in quantum field theory, assuming that we are adopting something like a Bohmian or many-worlds interpretation, (2) deciding whether Bohmian and/or many-worlds approaches are appealing, by seeing how they might be extended to quantum field theory and applied to familiar experiments, (3) arriving at a better picture of what might really be going on during particle position measurements, by studying them within certain (arguably promising) versions of quantum field theory that treat fields as more fundamental than particles.

The paper proceeds as follows:  Section \ref{NRQMsection} briefly reviews position measurements in non-relativistic quantum mechanics.  Section \ref{WFsection} moves to quantum field theory for a real scalar field, examining how particle wave functions can be transformed into field wave functionals.  Section \ref{Localizationsection} returns to the position measurements from section \ref{NRQMsection} and analyzes them within many-worlds and Bohmian versions of quantum field theory.

\section{\raggedright Position Measurements in Non-Relativistic Quantum Mechanics}\label{NRQMsection}

This section presents a simple position measurement in non-relativistic quantum mechanics that we will later revisit within relativistic quantum field theory.

\begin{figure}[tb]
\center{\includegraphics[width=13 cm]{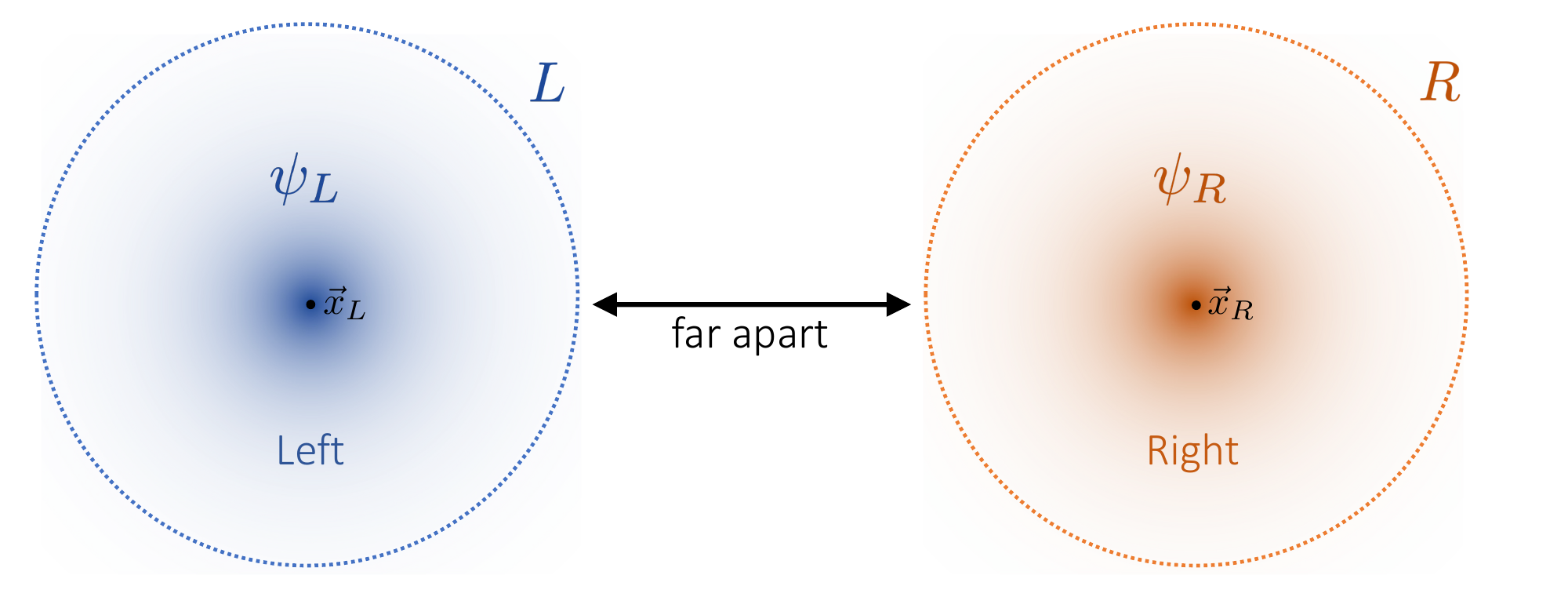}}
\caption{The Gaussian wave functions $\psi_L$ and $\psi_R$ are plotted here as clouds centered around the distant points $\vec{x}_L$ and $\vec{x}_R$.  The spherical regions $L$ and $R$ encircle these wave functions.}
  \label{wavefunctions}
\end{figure}

The Gaussian wave function
\begin{equation}
\psi_L(\vec{x})=\frac{1}{(2\pi \sigma^2)^{3/4}}e^{-\frac{|\vec{x}-\vec{x}_L|^2}{4\sigma^2}}
\label{psiL}
\end{equation}
describes a particle that is very likely to be found reasonably close to the point $\vec{x}_L$, where the $L$ subscript indicates that this point is on the left.  The constant $\sigma$ specifies the width of the wave packet.  Let us draw a sphere (that is large relative to $\sigma$) around $\vec{x}_L$ and label the region $L$ (figure \ref{wavefunctions}).  The particle is ``effectively localized'' within $L$, in the sense that the integral of psi-squared over $L$ is almost $1$.

The similar Gaussian wave function
\begin{equation}
\psi_R(\vec{x})=\frac{1}{(2\pi \sigma^2)^{3/4}}e^{-\frac{|\vec{x}-\vec{x}_R|^2}{4\sigma^2}}
\ ,
\label{psiR}
\end{equation}
describes a particle in the right region $R$.  Let us suppose that the centers of these two wave packets are very far apart, so that a light-speed signal would take a considerable amount of time to travel from $L$ to $R$.

Let us suppose that you begin with a particle that is in a superposition of these two states,
\begin{equation}
\psi_{LR}(\vec{x})=\frac{1}{\sqrt{2}}\left(\psi_{L}(\vec{x})+\psi_{R}(\vec{x})\right)
\ ,
\label{psiLR}
\end{equation}
and then look to see if the particle is within $L$.  If the particle is found in $L$, you know immediately that it will not be found in $R$ (and vice versa).

\begin{figure}[tb]
\center{\includegraphics[width=13 cm]{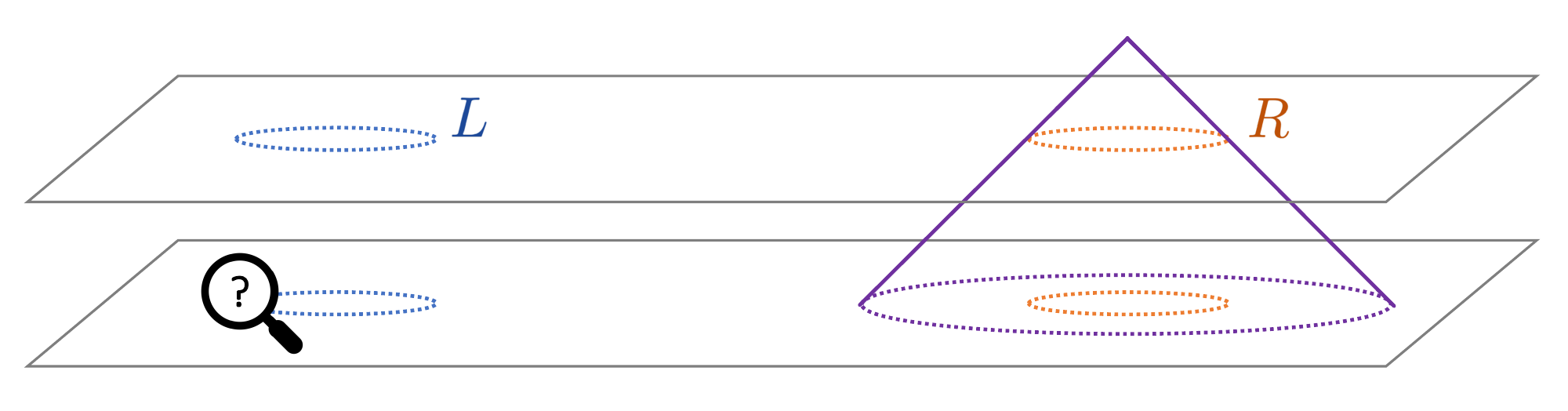}}
\caption{If the physics is local, looking for the particle within $L$ at one time should not have any effect on what occurs within $R$ a short time later.  The only features of the earlier time that should matter for determining what happens within $R$ at the later time are the features within the larger region that contracts at the speed of light to $R$ at the later time (the base of the contracting light-cone on the right).}
  \label{lightcones}
\end{figure}

It seems like there might be something non-local happening here, but to see if there really is, let us first clarify the standard for locality.  If the dynamics of a theory are relativistically local, then there is a light-speed limit on interactions.  Put more precisely, specifying what is happening within a given spherical region at some initial time should fix a unique future (allowed by the laws) for what occurs within the contracting light-cone with that region as its base (or a unique probability distribution, if the dynamics are stochastic).  Changes made to what is happening outside the initial region cannot alter the evolution within the contracting light-cone of that region.  This standard can be applied to show that a variety of different physical theories are local, including classical electromagnetism, the Klein-Gordon equation, and the Dirac equation.\footnote{See \citet{chuasebens2026} and references therein, especially \citet[ch.\ 9]{strauss2008} and \citet[sec.\ 5.4]{wald2022} for the case of classical electromagnetism.}  As non-relativistic quantum mechanics is a non-relativistic theory, you would not expect it to always satisfy this standard of locality.  Still, it is valuable to understand where non-locality arises.  Applying this standard to the case at hand, it would be a violation of locality if varying whether a measurement is performed in $L$ had any effect on the state of $R$ or its short-term evolution (figure \ref{lightcones}).

Adopting the many-worlds interpretation, the measurement looking for the particle in $L$ entangles the particle with the measuring device and the observer.  You end up with something like a superposition of $\psi_{L}(\vec{x})$, entangled with an observer who saw the particle on the left, and $\psi_{R}(\vec{x})$, entangled with an observer who did not see a particle on the left.  There is a world in which the observer sees a particle in $L$ and another world in which the observer sees no particle in $L$.  But, has there been any change within $R$?  At this point, we do not have a mathematical expression for the state of the region $R$, and thus we cannot definitively say whether the state of $R$ changed when the measurement was made in $L$.\footnote{There is a way to give a state of the particle within $R$ without going all the way to quantum field theory.  You can move from the non-relativistic quantum mechanics of a fixed number of particles to the non-relativistic quantum mechanics of a variable number of particles, where you allow superpositions of, say, 0 and 1 particles (see, e.g., \citealp{negele1998}).  Within that theoretical framework, it is possible write an initial reduced density matrix state for the right region $R$ that assigns some chance to a particle being found there and some chance to no particle being found there \citep[sec.\ 7.4]{durr2005b}.  This reduced density matrix for $R$ would not change when the measurement is conducted in $L$.  That neat story cannot be easily extended to relativistic quantum field theory, where it is difficult to assign particle reduced density matrices to regions whose evolution respects relativistic locality \citep{chuasebens2026}.\label{particleRDMfootnote}}

Like the many-worlds interpretation, Bohmian mechanics denies any true collapse of the wave function.  Unlike the many-worlds interpretation, the Bohmian version of non-relativistic quantum mechanics includes particles in addition to the wave function, and posits a non-local equation governing the motion of these particles.  In this scenario, there is an actual particle that initially might be in $L$ or $R$.  When you look to see if the particle is in $L$, you find it there if it was there already.  There is no obvious violation of locality yet.  However, we need to be careful to include everything in our analysis.  There is debate about how to understand the quantum state (the wave function) in Bohmian mechanics, but the most straightforward option is to treat it as a real thing (just like the particles).  Taking that approach, we must also ask whether there is any change to the quantum state within $R$ when you look for the particle in $L$.  As in the many-worlds interpretation, this is difficult to determine.  We do not yet have a state for the region $R$.  To find one, let us move to quantum field theory.

\section{\raggedright From Particle Wave Functions to Field Wave Functionals}\label{WFsection}

Formulating quantum field theory as a true quantum theory of fields, we can represent the quantum state as a wave functional evolving by a Schr\"{o}dinger equation.  For a single real scalar field, the quantum state can be expressed as a functional $\Psi[\phi]$ that takes as input the field values $\phi(\vec{x})$ everywhere in space.  This state evolves by a Schr\"{o}dinger equation,
\begin{align}
i \frac{\partial}{\partial t}\Psi[\phi; t] &= \hat{H}\Psi[\phi; t]
\nonumber
\\
\hat{H}&=\int d^3 \vec{x}\ \frac{1}{2}\bigg(\hat{\pi}^2(\vec{x})+|\vec{\nabla}\hat{\phi}(\vec{x})|^2+m^2\hat{\phi}(\vec{x})^2\bigg)
\ ,
\label{KGschrodinger}
\end{align}
where $\widehat{H}$ is the free Hamiltonian,\footnote{The Hamiltonian in \eqref{KGschrodinger} should really be normal-ordered (see \citealp[pg.\ 45--46]{hatfield}; \citealp[pg.\ 81]{greiner1996}; \citealp[sec.\ 7.3]{huang1998}).  The normal-ordering will be important in appendix \ref{schrodingerappendix}.\label{normalorderingfootnote}} $\hat{\phi}(\vec{x})$ is an operator (called the ``field operator'') that returns the field value at $\vec{x}$,
\begin{equation}
\hat{\phi}(\vec{x})\Psi[\phi]=\phi(\vec{x})\Psi[\phi]
\ ,
\label{fieldoperator}
\end{equation}
and $\hat{\pi}(\vec{x})$ is an operator (called the ``conjugate field momentum operator'') that takes a functional derivative at $\vec{x}$ (\citealp[eq.\ 10.9]{hatfield}),
\begin{equation}
\hat{\pi}(\vec{x})\Psi[\phi]=-i\frac{\delta}{\delta \phi(\vec{x})}\Psi[\phi]
\ .
\label{fieldmomentumoperator}
\end{equation}
The wave functional can be squared to get a probability density over field configurations:
\begin{equation}
p(\phi)=|\Psi[\phi]|^2
\ .
\label{fieldprobdensity}
\end{equation}
Above and throughout, we adopt units for which $\hbar=c=1$.

To find the state of a region $R$,\footnote{Wave functional reduced density matrix states for regions appear in \citet[pg.\ 445]{holzhey1994}; \citet[eq.\ 3.4.28]{susskind2005}; \citet{chuasebens2026}.  They provide a version of Wallace and Timpson's proposal that, in quantum field theory, the reduced density matrix for a region gives the state of that region (\citealp{wallacetimpson2010}; \citealp[ch.\ 8]{wallaceQM}; \citealp{timpsonwallace2026}).} let us start by separating the total field configuration $\phi(\vec{x})$ into a configuration $\phi^R(\vec{x})$, that is defined only over points $\vec{x}$ within $R$, and a configuration $\phi^{\bar{R}}(\vec{x})$, that is defined over points in $\bar{R}$ (the complement of $R$).  This allows us to write the wave functional $\Psi[\phi]$ as $\Psi[\phi^R;\phi^{\bar{R}}]$.  This state can alternatively be expressed as a density matrix,
\begin{equation}
\Psi[\phi^R;\phi^{\bar{R}}]\Psi^*[\phi'^R;\phi'^{\bar{R}}]
\ ,
\end{equation}
where $\phi^R$ and $\phi^{\bar{R}}$ together specify one complete field configuration, and $\phi'^R$ and $\phi'^{\bar{R}}$ specify another.  We can arrive at a reduced density matrix state\footnote{This state \eqref{fieldRDM} can alternatively be expressed as an operator by integrating over field configurations within $R$,
\begin{equation}
\hat{\rho}^R= \int \mathcal{D} \phi^{R}\mathcal{D} \phi'^{R}\  \rho^R[\phi^R;\phi'^R] |\phi^R\rangle\langle\phi'^R|
\ .
\end{equation}
} for $R$ by taking the full density matrix and tracing over field configurations outside of $R$
\begin{equation}
\rho^R[\phi^R;\phi'^R]= \int \mathcal{D} \phi^{\bar{R}}\  \Psi[\phi^R;\phi^{\bar{R}}]\Psi^*[\phi'^R;\phi^{\bar{R}}]
\ ,
\label{fieldRDM}
\end{equation}
where $\int \mathcal{D} \phi^{\bar{R}}$ is an integral over all possible field configurations within $\bar{R}$.  Narrowing our attention to the diagonal elements of the reduced density matrix (for which $\phi^R=\phi'^R$) gives a probability density over field configurations within $R$,
\begin{equation}
p(\phi^R)=\rho^R[\phi^R;\phi^R]= \int \mathcal{D} \phi^{\bar{R}}\  |\Psi[\phi^R;\phi^{\bar{R}}]|^2
\ ,
\label{fieldRDMdiag}
\end{equation}
which is the marginal probability distribution that results from taking the full probability distribution over field configurations \eqref{fieldprobdensity} and integrating over the field configurations outside of $R$.

The states of regions in quantum field theory are not \emph{separable}: the reduced density matrix state of the conjoined region $R_1 \cup R_2$ is not fixed by the reduced density matrix states of $R_1$ and $R_2$.\footnote{For more on separability, see \citet{timpsonbrown2002}; \citet{wallacetimpson2010}; \citet[ch.\ 8]{wallaceQM}; \citet{timpsonwallace2026}.}  Still, these non-separable states can be used to prove the locality of the theory's quantum state dynamics by the standard presented in section \ref{NRQMsection}.\footnote{\citet{waegellmcqueen2026} challenge the common idea that the reduced density matrix of a subsystem gives the state of that subsystem, and argue further that this imperils attempts to argue that the many-worlds interpretation---when applied to relativistic quantum field theory---has local dynamics.  \citet{norsen2026} argues that the standard for locality from section \ref{NRQMsection} becomes ambiguous in theories with non-separable states and prefers a disambiguation that renders a many-worlds version of quantum field theory non-local (as opposed to the standard applied here).}  Given the reduced density matrix state of a spherical region $R$, the evolution within the contracting light-cone with $R$ as its base is fixed by the dynamics \eqref{KGschrodinger} (\citealp[pg.\ 302--303]{wallaceQM}; \citealp{chuasebens2026}; \citealp[sec.\ 3.1.2]{timpsonwallace2026}).  This means that the unmodified (many-worlds) version of this quantum field theory is local.  Making the Bohmian move of adding an actual field in a particular configuration, as well as a guidance equation governing its evolution, would introduce non-locality (as will be discussed in section \ref{Bohmsection}).

From the Hamiltonian in \eqref{KGschrodinger}, one can calculate the ground state wave functional:\footnote{This is done in \citet[sec.\ 10.1]{hatfield}; \citet[sec.\ 4.1]{valentini1992}; \citet[sec.\ 2.12]{huang1998}.}
\begin{align}
\Psi_0[\phi]&=N_0 \exp\! \left[ -\frac{1}{2} \int d^3 \vec{x}\ \phi(\vec{x}) \sqrt{-\nabla^2 + m^2} \phi(\vec{x}) \right]
\nonumber
\\
&=N_0\exp\! \left[-\frac{1}{2(2\pi)^3}\int d^3 \vec{x} d^3 \vec{x}' d^3 \vec{k}\ \phi(\vec{x})\phi(\vec{x}')e^{i \vec{k} \cdot (\vec{x}-\vec{x}')}\sqrt{k^2+m^2}\right]
\ ,
\label{Psi0}
\end{align}
where $N_0$ is a complicated expression that ensures the normalization of the state.\footnote{This expression is explicitly derived in \citet[pg.\ 203--205]{hatfield}.}  Squaring this wave functional yields a probability density over field configurations \eqref{fieldprobdensity} that is peaked at the configuration where $\phi$ is zero everywhere.\footnote{See \citet[pg.\ 52]{valentini1992}; \citet[pg.\ 35]{huang1998}.}  The ground state wave functional is generally taken to be a state containing no particles, and thus may be called the ``vacuum state.''

Before we can ask how quantum field theory handles the simple position measurement from section \ref{NRQMsection}, we must first figure how to represent the initial non-relativistic single-particle wave function $\psi_{LR}(\vec{x})$ from \eqref{psiLR} as a wave functional.  Fortunately, there is a general way to go from wave functions to wave functionals.

In quantum field theory textbooks, you sometimes see the claim that the field operator $\hat{\phi}(\vec{x})$ acting on the vacuum creates a particle at $\vec{x}$.\footnote{See, e.g., \citet[eq.\ 10.41]{hatfield}; \citet[pg.\ 24]{peskinschroeder}.  There is a competing idea that it is the Newton-Wigner creation operator that creates a particle at a particular location (\citealp{fleming1999}; \citealp{fleming2000}; \citealp{falcone2024}; \citealp{chuasebens2026}).  For our purposes here, where we are primarily focused on the non-relativistic limit and low-energy physics, the two candidate creation operators are essentially equivalent and we can choose whichever is convenient.}  (The field operator's action on other states is more complicated, involving both creation and annihilation.)  Building on this idea, we can represent a general single-particle non-relativistic wave function $\psi(\vec{x})$ as a wave functional by using it as a prefactor for a superposition of particle states at different locations (\citealp[sec.\ 4.1]{valentini1992}; \citealp[pg.\ 54]{valentini1996}; \citealp[sec.\ 3.4.3]{struyve2010}):\footnote{This recipe for going from wave functions to wave functionals works well when applied at a single moment.  The general recipe \eqref{psitoPsitime} is given in appendix \ref{schrodingerappendix}.}
\begin{align}
\Psi_{\psi}[\phi]&\propto \int d^3 \vec{x}\ \psi(\vec{x})\hat{\phi}(\vec{x})\Psi_0[\phi]
\ ,
\label{psitoPsi0}
\end{align}
where the proportionality symbol ($\propto$) allows us to temporarily put off the task of normalizing the state.  Applying \eqref{fieldoperator}, we can replace the field operator with the field value,
\begin{align}
\Psi_{\psi}[\phi]&\propto \int d^3 \vec{x}\ \psi(\vec{x})\phi(\vec{x})\Psi_0[\phi] = \alpha_{\psi}[\phi] \Psi_0[\phi]
\ ,
\label{psitoPsi}
\end{align}
introducing the abbreviated notation,\footnote{This notation is similar to that used in \citet[pg.\ 53]{valentini1992}; \citet[pg.\ 14]{struyve2010}.}
\begin{equation}
\alpha_{\psi}[\phi]= \int d^3 \vec{x}\ \psi(\vec{x})\phi(\vec{x})
\ .
\label{alpha}
\end{equation}

If $\Psi_{\psi}[\phi]$ \eqref{psitoPsi} is the right way to represent the non-relativistic quantum state $\psi(\vec{x})$ within quantum field theory, then it should yield the standard probability density for particle position measurements.  To see that it does, note that (because there is only one particle\footnote{For a general wave functional, the integral of $|\langle \vec{x} |\Psi\rangle|^2$ over some region does not give the probability of finding a particle in that region.  If you began with a two-particle state, for example, $|\langle \vec{x} |\Psi\rangle|^2$ would be zero for all $\vec{x}$.  But, this does not mean that there is no chance of finding a particle anywhere.}) we can calculate the probability density for finding the particle at a given location by squaring the inner product of $\Psi_{\psi}[\phi]$ (which can be written as $|\Psi_{\psi}\rangle$) with the state of a particle at $\vec{x}$, $|\vec{x}\rangle\propto\hat{\phi}(\vec{x})|\Psi_0\rangle$,\footnote{The fact that the bra corresponding to the ket $|\vec{x}\rangle\propto\hat{\phi}(\vec{x})|\Psi_0\rangle$ is $\langle \vec{x} |=\langle \Psi_0 |i \hat{\pi}(\vec{x})$ can be seen by looking at the standard expansions of $\hat{\phi}(\vec{x})$ and $\hat{\pi}(\vec{x})$ in terms of creation operators for particular momenta, and noting that any annihilation operator acting on the vacuum yields zero.}
\begin{align}
p(\vec{x})&=|\langle \vec{x} |\Psi_{\psi}\rangle|^2
\nonumber
\\
&\propto |\langle \Psi_0 |i \hat{\pi}(\vec{x})|\Psi_{\psi}\rangle|^2
\nonumber
\\
&\propto \left| \int\mathcal{D} \phi\  \Psi^*_0[\phi] \frac{\delta}{\delta \phi(\vec{x})}  \int d^3 \vec{y}\ \psi(\vec{y})\phi(\vec{y})\Psi_0[\phi]  \right|^2
\ ,
\label{particleprobdensity0}
\end{align}
where the integral $\int\mathcal{D} \phi$ spans the space of field configurations and the move to the last line makes use of \eqref{fieldmomentumoperator} and \eqref{psitoPsi}.  Using the fact that $\frac{\delta \phi(\vec{y})}{\delta \phi(\vec{x})}=\delta(\vec{x}-\vec{y})$,\footnote{See \citet[eq.\ 9.4]{hatfield}.} this simplifies to
\begin{align}
p(\vec{x})&\propto |\psi(\vec{x})|^2 \int\mathcal{D} \phi\  |\Psi_0[\phi] |^2=|\psi(\vec{x})|^2
\ .
\label{particleprobdensity}
\end{align}
If the probability density is proportional to $|\psi(\vec{x})|^2$ and properly normalized, it must be equal to $|\psi(\vec{x})|^2$.  Thus, the position probability density from quantum field theory matches the probability density from non-relativistic quantum mechanics.  (One subtlety to note here is that we derived these probabilities from the standard quantum procedure of squaring inner products to get transition probabilities, not directly from the field configuration probability density in \eqref{fieldprobdensity}.  One could dig deeper and try to somehow derive these probabilities from \eqref{fieldprobdensity}, but we will not do so here.)

There is another feature that $\Psi_{\psi}[\phi]$ \eqref{psitoPsi} should have if it is truly the right way to write the non-relativistic quantum wave function $\psi(\vec{x})$ within quantum field theory: it must have the proper dynamics.  In the appropriate limit, the evolution of $\Psi_{\psi}[\phi]$ under the wave functional Schr\"{o}dinger equation \eqref{KGschrodinger} should parallel the evolution $\psi(\vec{x})$ under the ordinary Schr\"{o}dinger equation.  The two Schr\"{o}dinger equations do indeed align in this way, as is shown in appendix \ref{schrodingerappendix}.

In the non-relativistic (low-frequency) limit, where we set aside high-frequency (high-energy) modes to focus on low-energy physics, the vacuum and single-particle states can be put in a simpler form that will be useful in what follows.  Looking at \eqref{Psi0} and assuming that $m^2\gg k^2$, the vacuum state can be approximated as\footnote{In this limit, the ground state of the Klein-Gordon real scalar field matches the ground state of the Schr\"{o}dinger field analyzed in \citet{struyve2010}; \citet{schmelzer2010}.}
\begin{equation}
\Psi_0[\phi]=N_0 \exp\!  \left[ -\frac{m}{2} \int d^3 \vec{x}\ \phi^2(\vec{x}) \right]
\ ,
\label{Psi0NR}
\end{equation}
a simpler state that lacks vacuum entanglement.  Because the integral in the exponential sums over all locations, this state can be understood as a product of Gaussian distributions over the field values at every point in space (each peaked at $\phi(\vec{x})=0$).  For each of these Gaussians to be normalized, $N_0$ must be an infinite product of the normalization factors for each Gaussian\footnote{See \citet[eq.\ 9.45 \& 10.28]{hatfield}; \citet[sec.\ 3.4.1]{struyve2010}.\label{N0refs}}
\begin{equation}
N_0=\prod_{\vec{x}}\left(\frac{m}{\pi}\right)^{1/4}
\ .
\label{N0}
\end{equation}
In the non-relativistic limit, the $|\vec{\nabla}\hat{\phi}(\vec{x})|^2$ term in the Hamiltonian \eqref{KGschrodinger} can be dropped and we are left with a sum of separate harmonic oscillator Hamiltonians for the field values at each point in space.  The vacuum state \eqref{Psi0NR} is a product of harmonic oscillator ground states at every point $\vec{x}$.

Using the expression for the ground state in \eqref{Psi0NR}, the single-particle wave functional \eqref{psitoPsi} can be written as\footnote{This expression appears (without the normalization) in \citet[pg.\ 54]{valentini1996}.}
\begin{equation}
\Psi_{\psi}[\phi]= \sqrt{2m} \, N_0  \int d^3 \vec{x}\ \psi(\vec{x})\phi(\vec{x})\exp\! \left[ -\frac{m}{2} \int d^3 \vec{y}\ \phi^2(\vec{y}) \right]
\ ,
\label{psitoPsiNR}
\end{equation}
where the additional factor of $\sqrt{2m}$ is needed to normalize the state.\footnote{The $\sqrt{2m}$ appears in the non-relativistic limit of \citet[eq.\ 10.30]{hatfield}.}

This single-particle wave functional \eqref{psitoPsiNR} is widely spread over different possible field configurations.\footnote{See \citet[sec.\ 3.4.3]{struyve2010}; \citet{schmelzer2010}.}  Squaring it yields a probability density \eqref{fieldprobdensity} peaked at field configurations where
\begin{equation}
\phi(\vec{x})=\mbox{Re}\left[\frac{\psi(\vec{x})}{m\alpha_{\psi}[\phi]}\right]
\ ,
\end{equation}
for which the scalar field $\phi(\vec{x})$ looks somewhat like the wave function $\psi(\vec{x})$.\footnote{This claim about peaks can be proved by finding the field configurations for which $\frac{\delta |\Psi_{\psi}[\phi]|^2}{\delta \phi(\vec{x})}=0$.  The condition $\frac{\delta |\Psi_{\psi}[\phi]|^2}{\delta \phi(\vec{x})}=0$ is also satisfied when $\phi(\vec{x})$ is such that $\alpha_{\psi}[\phi]=0$, but for such field configurations the probability density is zero (and we are thus talking about minima, not maxima).}  If we assume that the wave function $\psi(\vec{x})$ is real, then the peaks of the probability density are at
\begin{equation}
\phi(\vec{x})=\pm \frac{\psi(\vec{x})}{\sqrt{m}}
\ ,
\label{realpeaks}
\end{equation}
where the scalar field closely resembles the wave function (as follows from the previous expression, \eqref{alpha}, and the normalization of $\psi(\vec{x})$).\footnote{\citet[pg.\ 53--54]{valentini1992} presents a different way of finding the peaks. He notes the peak at $\phi (\vec{x})=\frac{\psi(\vec{x})}{\sqrt{m}}$ but misses the peak at $\phi (\vec{x})=-\frac{\psi(\vec{x})}{\sqrt{m}}$.}  For a general \emph{complex-valued} $\psi(\vec{x})$, the probability density cannot have peaks where $\phi(\vec{x})$ is proportional to $\psi(\vec{x})$ because $\phi(\vec{x})$ is a \emph{real} scalar field.  Working instead with complex scalar quantum field theory, you can have peaks where $\phi(\vec{x})$ is proportional to $\psi(\vec{x})$ for any $\psi(\vec{x})$, as is discussed in appendix \ref{complexSFT}.

\section{\raggedright Position Measurements in Quantum Field Theory}\label{Localizationsection}

Now that we have discussed how to move from wave functions to wave functionals, let us analyze the position measurements from section \ref{NRQMsection} within the framework of quantum field theory.  What is really going on with the quantum field when you look for a particle that is in a superposition of being near you on the left or far away on the right?

\subsection{\raggedright The Wave Functional Evolution}\label{WFEsection}

In quantum field theory, we can use \eqref{psitoPsi} to represent the wave function for a particle on the left, $\psi_L(\vec{x})$ \eqref{psiL}, as a wave functional, 
\begin{align}
\Psi_{\psi_L}[\phi]&\propto \int d^3 \vec{x}\ \psi_L(\vec{x})\phi(\vec{x})\Psi_0[\phi] = \alpha_{\psi_L}[\phi] \Psi_0[\phi]
\ .
\label{psitoPsiL}
\end{align}
Squaring this yields a probability density over field configurations.  Working in the non-relativistic limit, this probability density has two peaks, $\phi (\vec{x})=\pm \frac{\psi_{L}(\vec{x})}{\sqrt{m}}$, both at field configurations for which the real scalar field $\phi(\vec{x})$ is proportional to $\psi_L(\vec{x})$.  The most likely field configurations are Gaussians centered within $L$.\footnote{If the full physical state is given by the wave functional (as in a many-worlds approach), in what sense can we say that the particle lies within region $L$?  \citet[pg.\ 10]{wallace2001} proposes that a particle is effectively localized within a region $L$ if and only if ``for any function $\hat{f}$ of field operators $\hat{\phi}$, $\hat{\pi}$, [$\langle \Psi |\hat{f}|\Psi\rangle - \langle \Psi_0 |\hat{f}|\Psi_0\rangle $] is negligibly small when $\hat{f}$ is evaluated for field operators outside [$L$], compared to its values when evaluated for field operators within [$L$].''}   The wave functional $\Psi_{\psi_R}[\phi]$ similarly yields a probability distribution peaked at field configurations proportional to $\psi_R(\vec{x})$, $\phi (\vec{x})=\pm \frac{\psi_{R}(\vec{x})}{\sqrt{m}}$.

The wave function $\psi_{LR}(\vec{x})$ \eqref{psiLR} is an equal superposition of the left state $\psi_L(\vec{x})$ \eqref{psiL} and the right state $\psi_R(\vec{x})$ \eqref{psiR}.  Looking at the method of translating from wave functions to wave functionals \eqref{psitoPsi}, it is apparent that $\Psi_{\psi_{LR}}[\phi]$ is an equal superposition of $\Psi_{\psi_L}[\phi]$ and $\Psi_{\psi_R}[\phi]$,
\begin{align}
\Psi_{\psi_{LR}}[\phi] 
&\propto \int d^3 \vec{x}\ \psi_{LR}(\vec{x})\phi(\vec{x})\Psi_0[\phi] = \alpha_{\psi_{LR}}[\phi] \Psi_0[\phi]
\nonumber
\\
&\propto \int d^3 \vec{x}\ \frac{1}{\sqrt{2}}\left(\psi_{L}(\vec{x})+\psi_{R}(\vec{x})\right)\phi(\vec{x})\Psi_0[\phi]
\nonumber
\\
&= \frac{1}{\sqrt{2}}\left(\Psi_{\psi_L}[\phi]+\Psi_{\psi_R}[\phi]\right)
\ .
\label{psitoPsiLR}
\end{align}
Because you are superposing a state that has a probability density with peaks where $\phi(\vec{x})\propto\psi_L(\vec{x})$ and a state has a probability density with peaks where $\phi(\vec{x})\propto\psi_R(\vec{x})$, you might expect $|\Psi_{\psi_{LR}}[\phi]|^2$ to have four peaks: two where $\phi(\vec{x})\propto\psi_L(\vec{x})$ and two where $\phi(\vec{x})\propto\psi_R(\vec{x})$.  That is, you might expect that the scalar field is likely to have either a big lump on the left or a big lump on the right.  In fact, $|\Psi_{\psi_{LR}}[\phi]|^2$ has peaks at $\phi (\vec{x})=\pm \frac{\psi_{LR}(\vec{x})}{\sqrt{m}}$ (as follows from the general observation about peaks at the end of section \ref{WFsection} and can be seen in the plots that are coming soon in section \ref{visualizingsection}).  The most likely field configurations have a small lump on the left and a small lump on the right.

Comparing these small lumps to $\frac{\psi_{L}(\vec{x})}{\sqrt{m}}$ or $\frac{\psi_{R}(\vec{x})}{\sqrt{m}}$ and using $\phi^2 (\vec{x})$ as a rough measure of size, we can call the small lumps ``half-size'' lumps.  It is hard to make the meaning of ``size'' precise here.  If we were talking about electrons, we might be able to say that, in the most likely field configurations, half of the charge is on the left and half of the charge is on the right.  But, the real scalar field is uncharged.  (Appendix \ref{complexSFT} discusses the charged complex scalar field.)  Another option is to consider the amount of energy that would be associated with each lump in the context of classical field theory by analyzing the energy density of the classical real scalar field: $\frac{1}{2}\left(\left(\frac{\partial \phi (\vec{x})}{\partial t}\right)^2+\left|\vec{\nabla} \phi (\vec{x})\right|^2+m^2 \phi^2 (\vec{x}) \right)$.\footnote{This energy density is a classical precursor to the Hamiltonian density operator that is integrated over in \eqref{KGschrodinger}.}  However, this energy density depends on $\frac{\partial \phi (\vec{x})}{\partial t}$ and thus is not immediately fixed by specifying a classical field configuration.  For our purposes here, we can leave open how exactly size should be defined.

The reduced density matrix derived from $\Psi_{\psi_{LR}}[\phi]$ for region $R$ yields a probability distribution over field configurations $\phi^R(\vec{x})$ within $R$ \eqref{fieldRDMdiag}.  This probability distribution is interesting to study because it will be left unchanged by the measurement performed to look for a particle within $L$.  This probability distribution has peaks at field configurations $\phi^R(\vec{x}) =\pm\frac{\psi_R(\vec{x})}{\sqrt{2 m}}$ where there is a small field lump within $R$ (as is shown in appendix \ref{peakappendix}).

For many of our purposes here, we do not need any explicit model as to how the position measurement is conducted to look for the particle within $L$.  Such a model is not needed analyze the initial wave functional $\Psi_{\psi_{LR}}[\phi]$ or the initial reduced density matrix state of $R$.  It is also not needed to analyze what happens within $R$ when the measurement is made to see if the particle is in $L$.  The reduced density matrix of $R$ remains unchanged, regardless of how the measurement is conducted.  Still, a simple model of measurement is helpful for understanding what happens within $L$ when the measurement is conducted, and what we should expect should a subsequent measurement be conducted to look for the particle within $R$.

Following \citet[pg.\ 55]{valentini1992}, let us introduce a single quantum variable $y$ to represent the recorded result of the measurement and an apparatus wave function over this variable, $\chi(y)$. (It would of course be more accurate to record the result of the measurement in the state of some quantum field, but this simple model will suffice for our purposes.\footnote{To work towards a more realistic model, one might look at the discussions of the photoelectric and Compton effects in \citet[sec.\ II.5.1 and II.7]{bohm1987}; \citet[sec.\ 4 and 6]{kaloyerou1994}.})  Let the initial state of the detector be a Gaussian $\chi_0(y)$ centered at $y=0$ and the two record states be a Gaussian $\chi_L(y)$ centered at $y=1$, if the particle is found in $L$, and a Gaussian $\chi_R(y)$ centered at $y=-1$, if the particle is not found in $L$ (where $\chi_L(y)$ and $\chi_R(y)$ are sufficiently tightly peaked that $\int d^3y\ \chi_L(y)\chi_R(y) \approx 0$).  For the appropriate idealized measurement setup, the pre- and post-measurement states of scalar field and detector might be written as:
\begin{equation}
\Psi_{\psi_{LR}}[\phi]\chi_0(y)\longrightarrow\frac{1}{\sqrt{2}}\Psi_{\psi_{L}}[\phi]\chi_L(y)+\frac{1}{\sqrt{2}}\Psi_{\psi_{R}}[\phi]\chi_R(y)
\ .
\label{idealmeasurement}
\end{equation}
To see that this evolution leaves the probability density over field configurations in $R$ unchanged,\footnote{You might also wonder whether this evolution alters the probabilities for finding the particle at different locations within $R$.  There are some barriers to calculating such probabilities in a similar way to the field probabilities, as problems arise when you try to trace over the complement of $R$ to get a well-behaved \emph{particle} reduced density matrix for $R$ (as was mentioned in footnote \ref{particleRDMfootnote} and is discussed in \citealp{chuasebens2026}).  That being noted, one thing we can do is to trace over just the apparatus variable $y$ to get a reduced density matrix for the field (everywhere) and use this (in an extension of \eqref{particleprobdensity0} to density matrices) to generate a probability density over particle locations.  That probability density would not change within $R$ when the measurement is conducted within $L$.  Of course, if you know the outcome of the measurement within $L$, then this is not the probability density that you should assign to finding the particle at locations within $R$.  You know which term in \eqref{idealmeasurement} is relevant and you can simply use $\Psi_{\psi_{L}}[\phi]$ or $\Psi_{\psi_{R}}[\phi]$ in \eqref{particleprobdensity0}.} note that when you integrate over $y$ and the field configurations in $\bar{R}$, you get
\begin{align}
p(\phi^R)&=\rho^R[\phi^R;\phi^R]=\int d y \mathcal{D} \phi^{\bar{R}}\ \left|\frac{1}{\sqrt{2}}\Psi_{\psi_{L}}[\phi]\chi_L(y)+\frac{1}{\sqrt{2}}\Psi_{\psi_{R}}[\phi]\chi_R(y)\right|^2
\nonumber
\\
&=\frac{1}{2} \int d y \mathcal{D} \phi^{\bar{R}}\ \Big\{|\Psi_{\psi_{L}}[\phi]|^2|\chi_L(y)|^2+\Psi^*_{\psi_{L}}[\phi]\Psi_{\psi_{R}}[\phi]\chi^*_L(y)\chi_R(y)
\nonumber
\\
&\quad\quad+\Psi^*_{\psi_{R}}[\phi]\Psi_{\psi_{L}}[\phi]\chi^*_R(y)\chi_L(y)+|\Psi_{\psi_{R}}[\phi]|^2|\chi_R(y)|^2\Big\}
\nonumber
\\
&=\frac{1}{2}\int \mathcal{D} \phi^{\bar{R}}\ \left\{|\Psi_{\psi_{L}}[\phi]|^2+|\Psi_{\psi_{R}}[\phi]|^2 \right\}
\ ,
\end{align}
which agrees with the probability density that you would get from the pre-measurement state $\Psi_{\psi_{LR}}[\phi]\chi_0(y)$ (see \eqref{RDMpeak2} in appendix \ref{peakappendix}). 

\subsection{\raggedright Visualizing the Measurement Process}\label{visualizingsection}

\begin{figure}[tb]
\center{\includegraphics[width=12 cm]{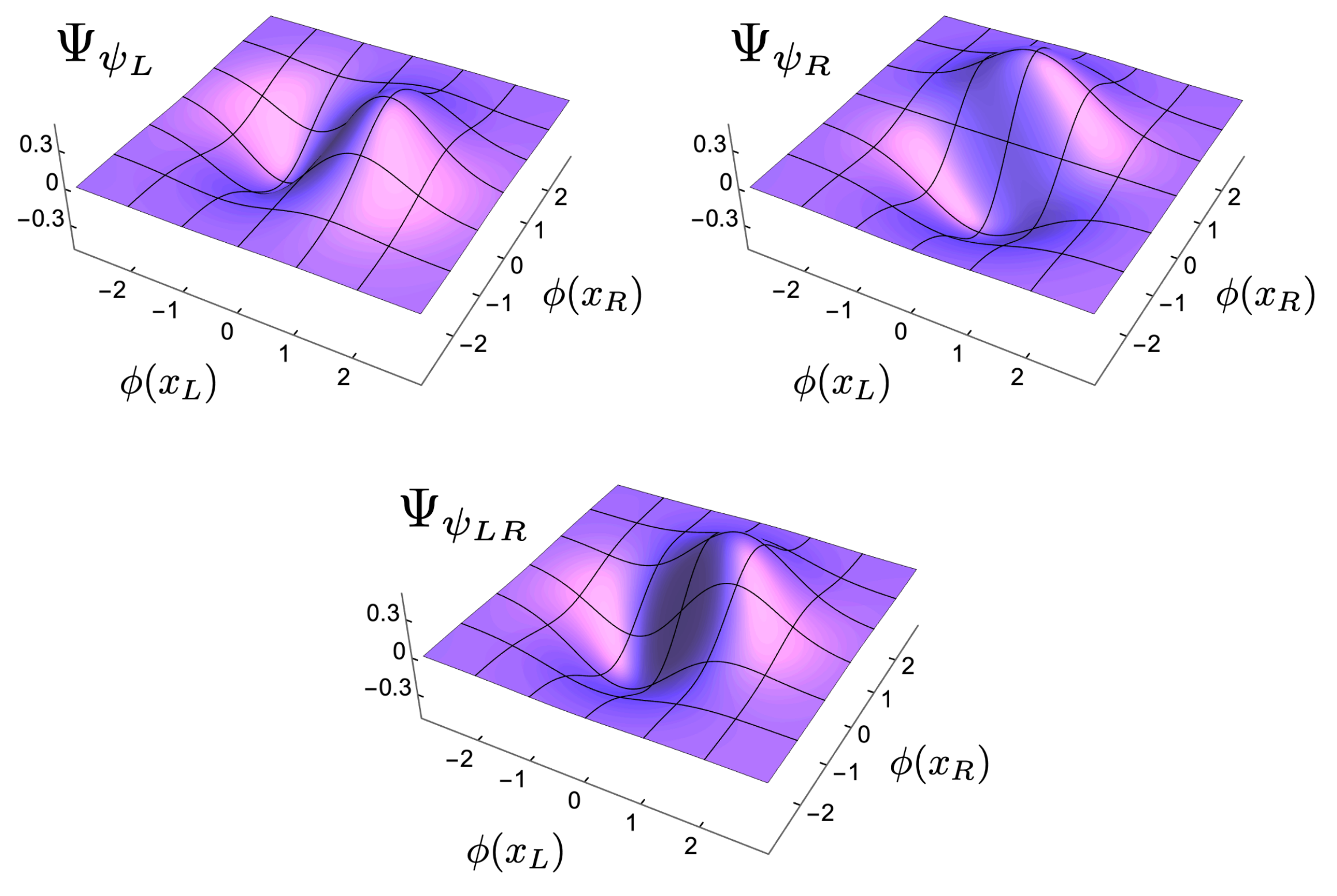}}
\caption{These plots show three wave functionals on an idealized space that only has two points, $x_L$ and $x_R$.  The field values are demarcated in increments of $\frac{1}{\sqrt{m}}$.  Here we see visually how an equal superposition of $\Psi_{\psi_{L}}[\phi]$ and $\Psi_{\psi_{R}}[\phi]$ yields $\Psi_{\psi_{LR}}[\phi]$.}
  \label{addition}
\end{figure}

\begin{figure}[p!]
\center{\includegraphics[width=13 cm]{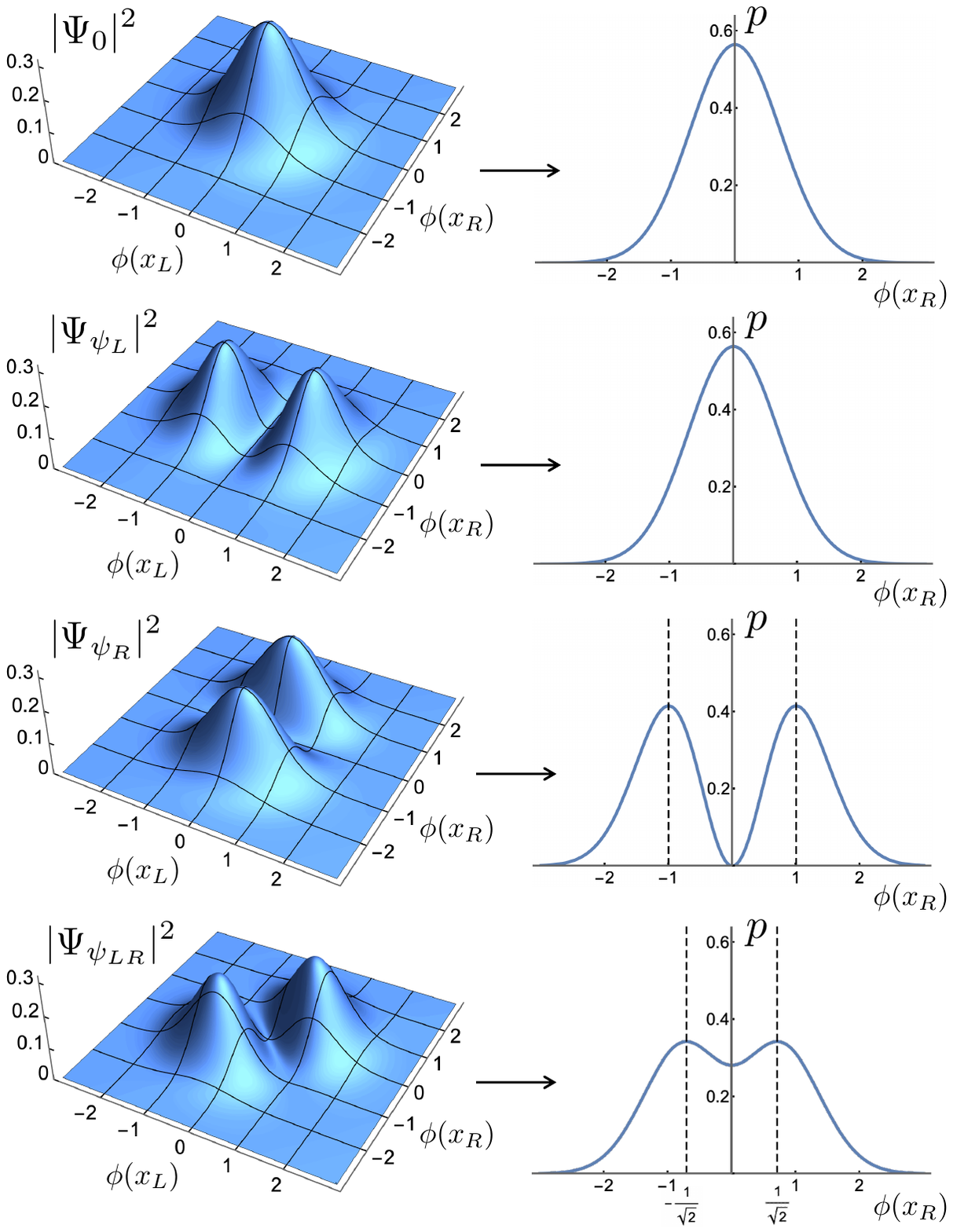}}
\caption{These plots show the full and marginal probability densities for four wave functionals on an idealized space that only has two points, $x_L$ and $x_R$: \eqref{Psi0NR2p} and \eqref{Psi1NR2p}.  The plots on the left show the full probability densities over field values at $x_L$ and $x_R$.  The plots on the right show the probability densities over $\phi(x_R)$ that you arrive at by integrating out the dependence on $\phi(x_L)$.  The field values are demarcated in increments of $\frac{1}{\sqrt{m}}$.}
  \label{peakfigures}
\end{figure}

To get a better feel for the wave functionals at hand, consider a simplified scenario.  Imagine that the universe only contains two points, $x_L$ and $x_R$.  The wave function $\psi_L$ becomes $|x_L\rangle$ and $\psi_{LR}$ becomes $\frac{1}{\sqrt{2}}|x_L\rangle+\frac{1}{\sqrt{2}}|x_R\rangle$.  The vacuum wave functional in the non-relativistic limit \eqref{Psi0NR} becomes
\begin{equation}
\Psi_0[\phi]=\left(\frac{m}{\pi}\right)^{1/2} \exp\!  \left[ -\frac{m}{2} \left(\phi^2(x_L)+\phi^2(x_R)\right) \right]
\ ,
\label{Psi0NR2p}
\end{equation}
and the single-particle states \eqref{psitoPsiNR} that we are interested in here become
\begin{align}
\Psi_{\psi_L}[\phi]&=\sqrt{2m}\left(\frac{m}{\pi}\right)^{1/2}\phi(x_L) \exp\!  \left[ -\frac{m}{2} \left(\phi^2(x_L)+\phi^2(x_R)\right) \right]
\nonumber
\\
\Psi_{\psi_R}[\phi]&=\sqrt{2m}\left(\frac{m}{\pi}\right)^{1/2}\phi(x_R) \exp\!  \left[ -\frac{m}{2} \left(\phi^2(x_L)+\phi^2(x_R)\right) \right]
\nonumber
\\
\Psi_{\psi_{LR}}[\phi]&=\sqrt{2m}\left(\frac{m}{\pi}\right)^{1/2}\left(\frac{1}{\sqrt{2}}\phi(x_L)+\frac{1}{\sqrt{2}}\phi(x_R)\right) \exp\!  \left[ -\frac{m}{2} \left(\phi^2(x_L)+\phi^2(x_R)\right) \right]
\label{Psi1NR2p}
\ .
\end{align}
These are real-valued functions of two variables that can be easily plotted, showing how the first two combine to yield the third (figure \ref{addition}).  The vacuum wave functional $\Psi_0[\phi]$ is a harmonic oscillator ground state for both field values.  The state representing a particle on the left, $\Psi_{\psi_L}[\phi]$, is a harmonic oscillator ground state in $\phi(x_R)$ times a first-excited state in $\phi(x_L)$ (and $\Psi_{\psi_R}[\phi]$ is vice versa).  The state $\Psi_{\psi_{LR}}[\phi]$ is an equal superposition of $\Psi_{\psi_L}[\phi]$ and $\Psi_{\psi_R}[\phi]$.

The four wave functionals above can be squared to give probability distributions over the field values at $x_L$ and $x_R$ (figure \ref{peakfigures}).  The probability distribution derived from the vacuum wave functional has a single peak at $\left(\phi(x_L)=0, \phi(x_R)=0\right)$.  The probability distributions derived from the other wave functionals each have two peaks, at field configurations that resemble the wave functions from which they have been built.  These peaks are at $\left(\phi(x_L)=\pm \frac{1}{\sqrt{m}}, \phi(x_R)=0\right)$ for $\Psi_{\psi_L}[\phi]$, at $\left(\phi(x_L)=0,\phi(x_R)=\pm \frac{1}{\sqrt{m}}\right)$ for $\Psi_{\psi_L}[\phi]$, and at $\left(\phi(x_L)=\pm\frac{1}{\sqrt{2m}}, \phi(x_R)=\pm\frac{1}{\sqrt{2m}}\right)$ for $\Psi_{\psi_L}[\phi]$

You can integrate the probability distributions derived from each wave functional over the field values at $x_L$, to get probability distributions over the field values at $x_R$ alone, as in \eqref{fieldRDMdiag} (figure \ref{peakfigures}).  The probability distribution derived from $\Psi_{\psi_R}[\phi]$ has maxima that correspond to a large lump in $R$, $\phi(x_R)=\pm \frac{1}{\sqrt{m}}$, and has minima corresponding to no lump in $R$, $\phi(x_R)=0$.  The probability distribution derived from $\Psi_{\psi_{LR}}[\phi]$ has maxima that correspond to a small lump in $R$, $\phi(x_R)=\pm \frac{1}{\sqrt{2 m}}$, and has minima corresponding to lumps of opposite sign in $L$ and $R$, $\phi(x_L)=-\phi(x_R)$.

\begin{figure}[tb]
\begin{addmargin}[-20 pt]{0 pt}
\center{\includegraphics[width=13 cm]{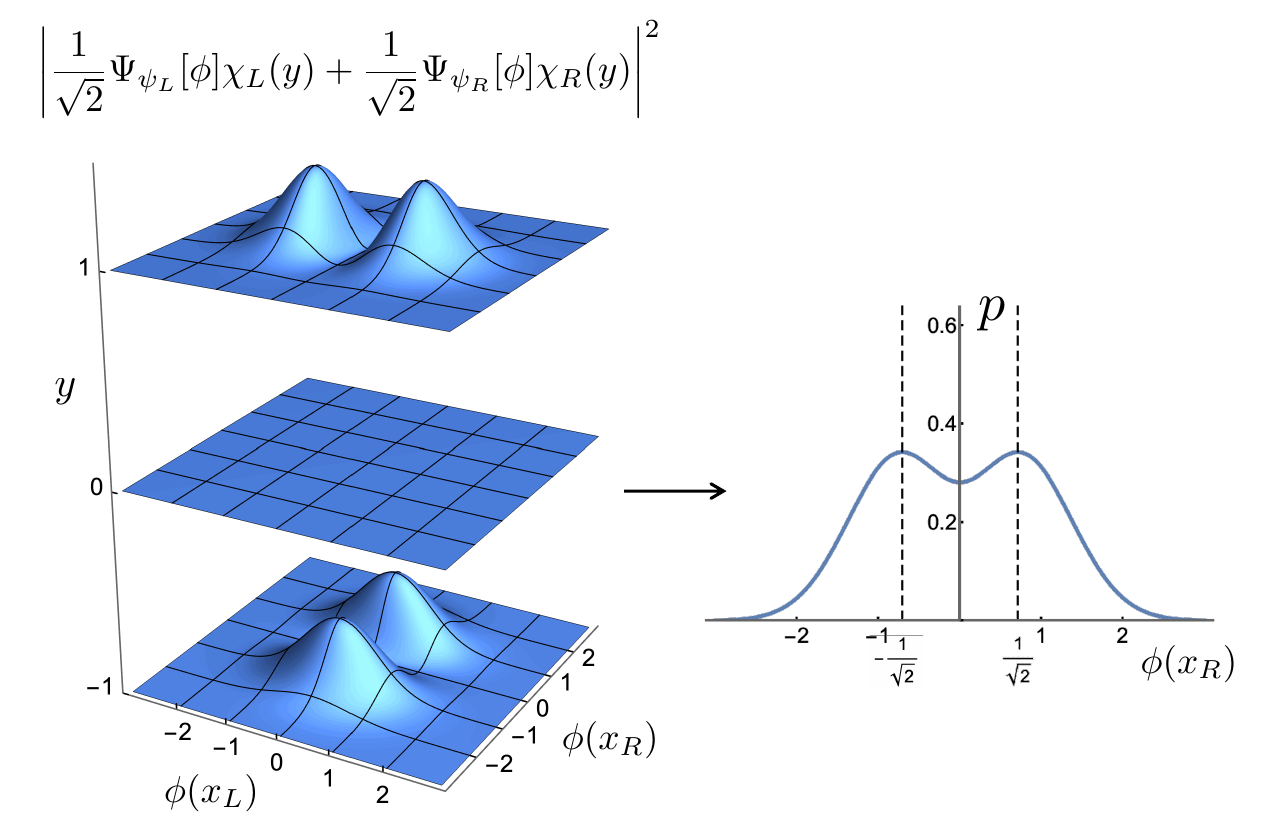}}
\caption{The left plot shows the post-measurement combined quantum state of a measurement apparatus (represented by the variable $y$) and scalar field $\phi$ \eqref{idealmeasurement}, on an idealized space with just two points, $x_L$ and $x_R$ (as in figure \ref{peakfigures}).  Three slices are shown, at $y=-1$, $0$, and $1$.  For each slice, the height indicates the probability density.  As should be plausible from the figure, integrating over $y$ and $\phi(x_L)$ yields the probability density over $\phi(x_R)$ plotted on the right.  This post-measurement probability density for $\phi(x_R)$ matches the pre-measurement probability density that can be derived from $\Psi_{\psi_{LR}}[\phi]$ and is plotted in the bottom-right of figure \ref{peakfigures} (which is the average of the two probability densities above it).}
  \label{peakfigures2}
  \end{addmargin}
\end{figure}

This probability distribution remains unchanged when one looks for the particle on the left.  The measurement process can be modeled by the evolution in \eqref{idealmeasurement}.  The wave functional separates into two pieces corresponding to the two possible outcomes, as depicted in figure \ref{peakfigures2}.

Moving forward, let us exit the two-point universe and return to ordinary space, referring back to the two-point universe when it is useful for visualizing what is happening.

\subsection{\raggedright The Many-Worlds Story}

We now have the pieces in place to understand what is happening during position measurements within a many-worlds version of relativistic quantum field theory.  The story will be told in two different ways because there is currently debate as to whether the branching that occurs upon measurement in the many-worlds interpretation should be regarded as local or global.  (No attempt will be made here to settle that debate.)  On \citeauthor{wallaceQM}'s \citeyearpar[ch.\ 8]{wallaceQM} picture of branching as a local phenomena, quantum measurements lead to a branching of worlds at the location of the measurement that then spreads out over time (no faster than the speed of light).\footnote{For more on the local branching picture, see \citet{timpsonwallace2026, blackshaw2026, bacciagaluppi2026}.}  On the alternative picture of branching as a global phenomena, branching is understood as occurring immediately everywhere when measurements are performed anywhere (because the universal quantum wave function splits into separate pieces that will never again interact non-negligibly).\footnote{The idea that branching may be regarded as global is defended in \citet{sebenscarroll2018, ney2025, ney2026, chuasebens2026}.}

In our measurement scenario, the initial wave functional describing a particle that is equally likely to be found on the right or the left is $\Psi_{\psi_{LR}}[\phi]$ \eqref{psitoPsiLR}.  The amplitude-squared of this wave functional has a fairly wide spread.  In the non-relativistic limit, it is peaked around field configurations that are proportional to $\psi_{LR}$---field configurations where there is a half-size lump on the left and a half-size lump on the right (as in the lower-left plot from figure \ref{peakfigures}).  At this time, the reduced density matrix for the right region $R$ has a diagonal part \eqref{fieldRDMdiag} (giving the probability distribution over field configurations within $R$), $\rho^L_{\Psi_{\psi_{LR}}}[\phi^R,\phi^R]$, that is peaked at field configurations where there is a half-size lump in $R$ (as in the lower-right plot from figure \ref{peakfigures}).  To simplify the language in this section, we can just say that the reduced density matrix is peaked at such field configurations (leaving the ``diagonal part'' implicit).

Because looking for the particle on the left does not change the reduced density matrix state on the right (as was discussed in section \ref{WFEsection}), one might adopt a local view of branching where the measurement leads to a branching of worlds on the left but not on the right.  Adopting this local view of branching, looking for the particle on the left leads to a branching on the left into (i) a world where the particle is found on the left, the reduced density matrix state of the region $L$ matches what you would derive from $\Psi_{\psi_L}[\phi]$, $\rho^L_{\Psi_{\psi_L}}$, peaked around field configurations within $L$ that contain a full-sized lump within $L$, and (ii) a world where the particle is not found, the reduced density matrix state for the left region is the one that you would derive from $\Psi_{0}[\phi]$, $\rho^L_{\Psi_{0}}$, peaked at the field configuration where the scalar field is zero within $L$.  On the right, the reduced density matrix is unaltered by this measurement and is still peaked at field configurations where there is a half-sized lump in $R$.

\begin{figure}[tb]
\center{\includegraphics[width=13 cm]{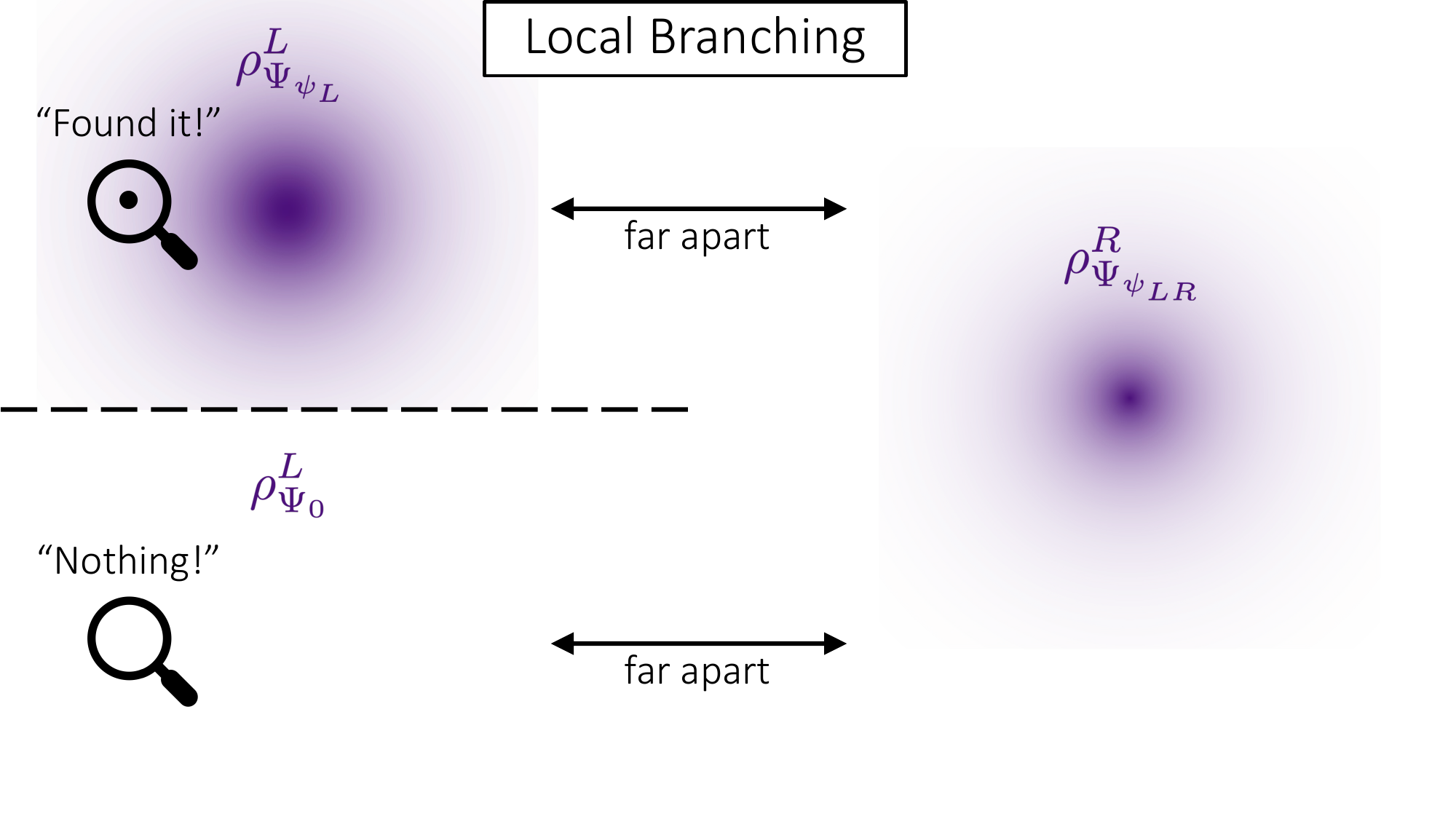}}
\caption{On a local view of branching, looking for a particle on the left yields a branching of worlds on the left but not on the right.  The purple clouds are incomplete representations of the reduced density matrix states, only depicting the peak field configurations.}
  \label{localbranching2}
\end{figure}

Looking for the particle on the right immediately after the first branching would lead to another similar branching event.  These two branching events would spread and eventually meet, leaving you with a world in which the particle was found on the left and not the right, and another world where the outcomes were opposite.\footnote{This kind of spreading and meeting of branches is depicted in \citet[fig.\ 8.2]{wallaceQM}.}

\begin{figure}[tb]
\center{\includegraphics[width=13 cm]{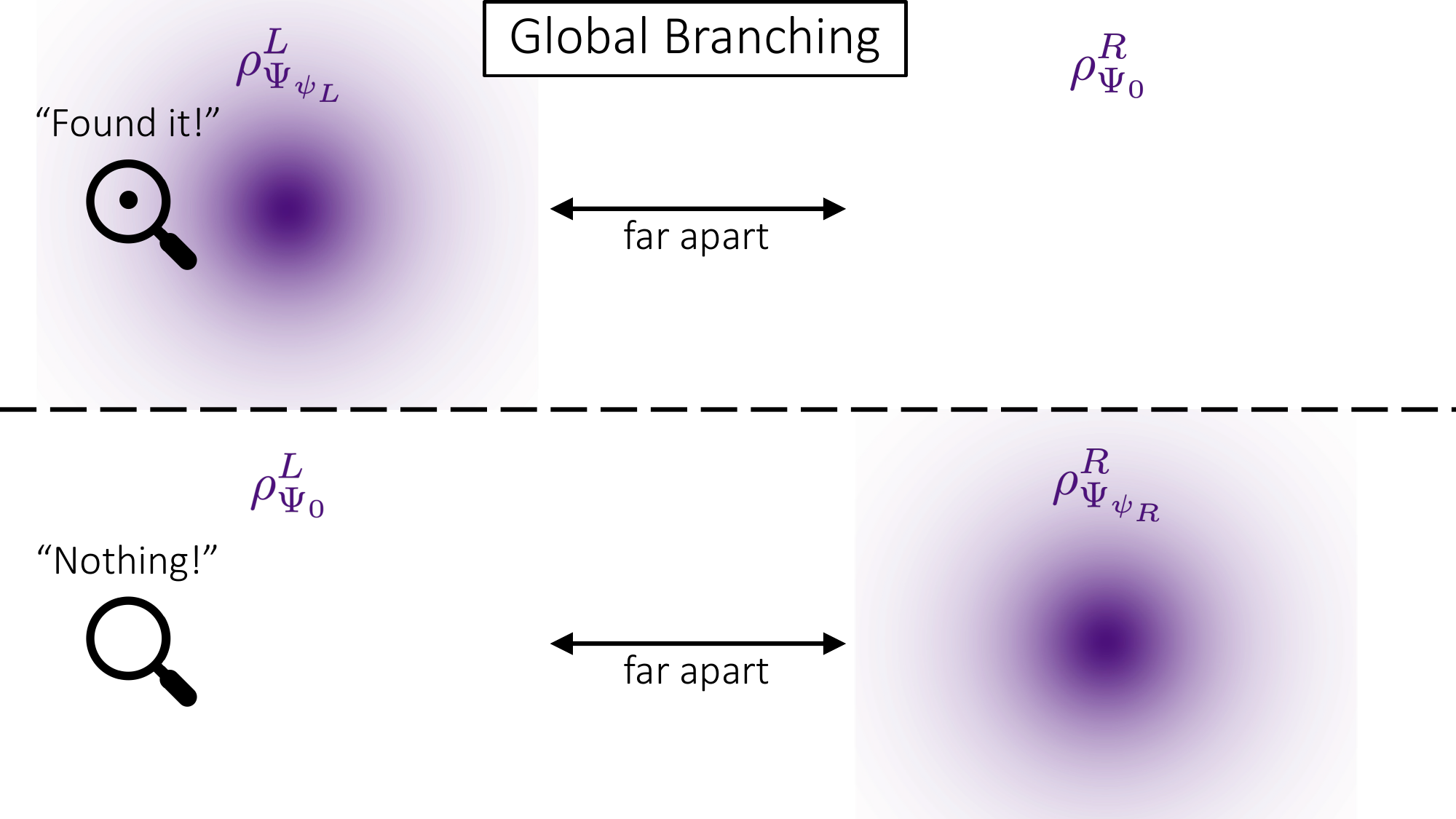}}
\caption{On a global view of branching, looking for a particle on the left yields a branching of worlds everywhere.  In each branch, the particle is either on the left or on the right.}
  \label{globalbranching2}
\end{figure}

Let us back up and analyze this scenario again, this time adopting a global view of branching.  Taking this perspective, looking for the particle on the left causes branching everywhere.  The two branches correspond to the two terms in the post-measurement state \eqref{idealmeasurement}.  There is one branch where the particle is found on the left, the reduced density matrix state on the left is $\rho^L_{\Psi_{\psi_L}}$ (peaked around field configurations where there is a full-sized lump in $L$), and the state on the right is $\rho^R_{\Psi_{0}}$ (peaked around there being nothing in $R$).  There is another branch where the particle is not found on the left, the reduced density matrix state on the left is $\rho^L_{0}$ (peaked around there being nothing in $L$), and the state on the right is $\rho^R_{\Psi_{\psi_R}}$ (peaked around there being a full-sized lump in $R$).  Still, the full across-all-branches reduced density matrix state of $R$ remains $\rho^R_{\Psi_{\psi_{LR}}}$ (peaked around there being a half-sized lump in $R$), and thus there is arguably no violation of relativistic locality here.  (Choosing to divide the wave function into branches in a particular way arguably cannot introduce non-locality where there was none in the underlying dynamics.)  Global branching is shown in figure \ref{globalbranching2}.  Looking back at the depiction of the idealized post-measurement state in figure \ref{peakfigures2}, the top slice can be identified as one branch and the bottom slice as another.

On the global branching picture, looking for the particle on the right immediately after looking on the left would not yield any further branching.  The apparatus on the right would simply become entangled with the field and the apparatus on the left.  Paralleling our treatment of the left detector, we can introduce a record variable $z$ for the right detector and denote the initial state of the detector as $\xi_0(z)$ (centered at $z=0$).  The post-measurement states are $\xi_L(z)$ (centered at $z=-1$), if the particle is not found in $R$, and $\xi_R(z)$ (centered at $z=1$), if the particle is found in $R$.  Then, the full evolution over the two measurements would be
\begin{align}
\Psi_{\psi_{LR}}[\phi]\chi_0(y)\xi_0(z)\longrightarrow&\frac{1}{\sqrt{2}}\Psi_{\psi_{L}}[\phi]\chi_L(y)\xi_0(z)+\frac{1}{\sqrt{2}}\Psi_{\psi_{R}}[\phi]\chi_R(y)\xi_0(z)
\nonumber
\\
&\longrightarrow\frac{1}{\sqrt{2}}\Psi_{\psi_{L}}[\phi]\chi_L(y)\xi_L(z)+\frac{1}{\sqrt{2}}\Psi_{\psi_{R}}[\phi]\chi_R(y)\xi_R(z)
\ ,
\label{idealmeasurement2}
\end{align}
extending \eqref{idealmeasurement}.  In \eqref{idealmeasurement2}, the second measurement changes what is happening in each branch but does not split the full quantum state of field and detector into more separate pieces.

One of the main virtues of the many-worlds interpretation is that it can account for the results of quantum experiments without violating locality.  Here we have seen how that virtue can be maintained when you analyze particle position measurements within quantum field theory, whether you regard branching as local or global.

\subsection{\raggedright The Bohmian Story}\label{Bohmsection}

One way to develop a Bohmian version of quantum field theory is to keep the locally-evolving wave functional from the many-worlds approach and add a field $\phi(\vec{x})$ that is always in a particular definite configuration, guided by the wave functional via a non-local guidance equation.\footnote{This kind of Bohmian approach is discussed in \citet{valentini1992, valentini1996, holland1993, kaloyerou1994, kaloyerou1996, struyve2010}.  There are other Bohmian approaches to quantum field theory.  Some add particles instead of fields \citep{durr2004, durr2005, tumulka2018, tumulka2022, tumulka2025, deckert2019, durr2020}.  Others propose adding both particles and fields \citep{bohm1987, bohmhiley1993}.}  For example, if the wave functional is $\Psi_{\psi_L}[\phi]$ (describing a particle on the left), the actual field configuration $\phi(\vec{x})$ might resemble the Gaussian $\psi_L(\vec{x})$ (if the true field configuration is near one of the peaks of probability distribution, in the non-relativistic limit).

In this Bohmian approach, there is no point particle, just a lump in the field.  As \citet[pg.\ 54]{valentini1992} puts it, ``If $\psi$ is a well localised Gaussian of width $\Delta x$, corresponding to an approximately classical `particle', then the field will simply be a `lump' of size $\Delta x$.''  (At least, that is the kind of field configuration that is most probable.)  Considering the ground state for an electron in a hydrogen atom (setting aside spin), \citet[pg.\ 54]{valentini1992} writes that ``the `particle' is actually spread over the Bohr radius.''  This understanding of what electrons are doing within atoms is a radical departure from the common idea that electrons are point particles and atoms are mostly empty space \citep{electronchargedensity}.

If we begin with the wave functional $\Psi_{\psi_{LR}}[\phi]$, the probability density has peaks at field configurations where there is a half-sized lump in $L$ and a half-sized lump in $R$ (as in the bottom-left plot of figure \ref{peakfigures}).  If the actual field is in a configuration like that, you might say that initially half of the particle is on the left and half is on the right (even though, by \eqref{particleprobdensity}, we know that when we look for it the particle is equally likely to be found---in its entirety---on either the left or the right).

\begin{figure}[tb]
\center{\includegraphics[width=13 cm]{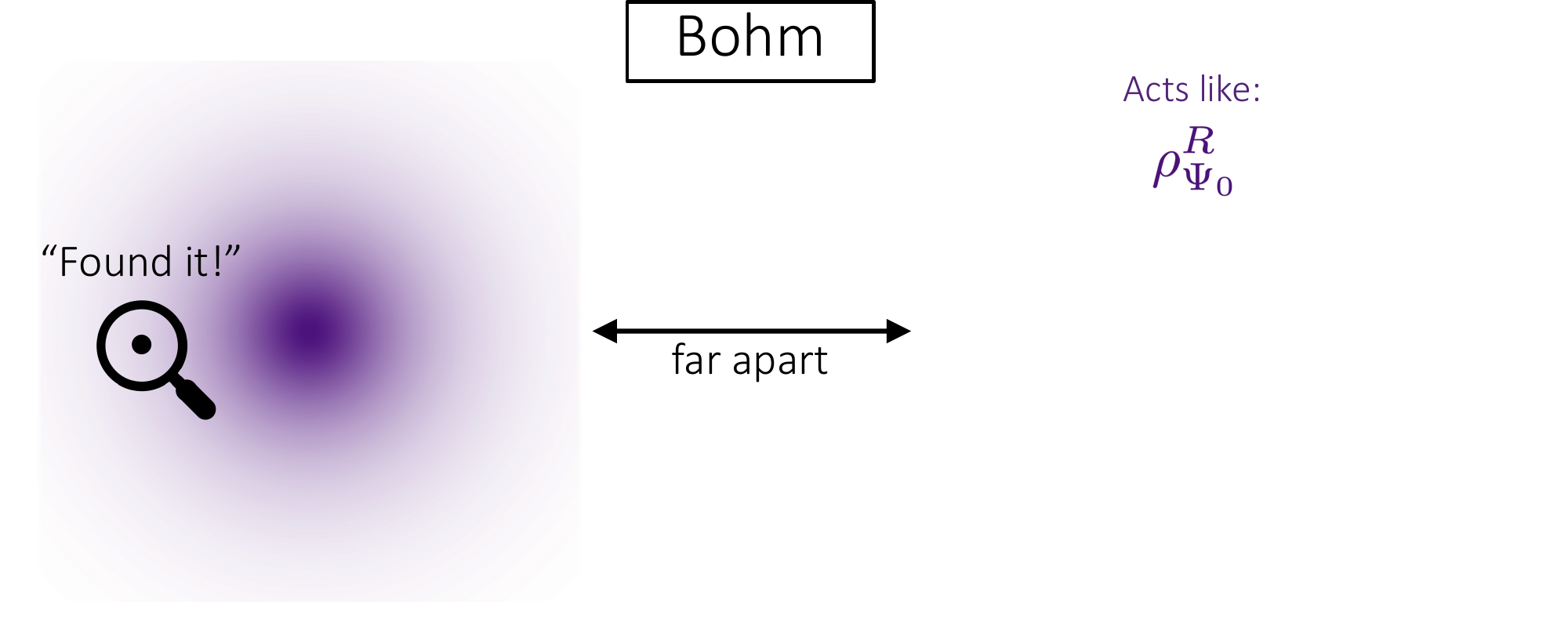}}
\caption{Conditionalizing on the fact that the particle was found on the left, you can use $\rho^R_{\Psi_0}$ to calculate both the expected field configuration on the right and the future evolution of that field configuration in a measurement conducted to look for the particle on the right.}
  \label{bohm2}
\end{figure}

When the measurement is performed on the left to determine whether the particle is in that region, the wave functional will evolve as in \eqref{idealmeasurement}.  If the particle is found, then for the sake of assigning probabilities over field configurations and calculating future time evolution, we can treat the post-measurement quantum state as $\Psi_{\psi_{L}}$ and the post-measurement quantum state within $R$ as $\rho^R_{\Psi_{\psi_L}}=\rho^R_{\Psi_{0}}$.  Even though the true reduced density matrix state of $R$ is not altered by the measurement in $L$, the measurement gives us information about the actual field configuration within $R$ and its future evolution.  The pre-measurement probability density derived from $\rho^R_{\Psi_{\psi_{LR}}}$ is an average of the probability density that you would derive from $\rho^R_{\Psi_{\psi_{L}}}$ and $\rho^R_{\Psi_{\psi_{R}}}$ (just as the bottom-right plot in figure \ref{peakfigures} is an average of the two plots above it).  Learning the result of the measurement tells you which of these probability distributions you should use to set your expectations about the field configuration on the right.  If the particle is found on the left, you should use $\rho^R_{\Psi_{\psi_L}}=\rho^R_{\Psi_{0}}$ and expect the field values to be near-zero within $R$ (figure \ref{bohm2}).  The actual field configuration on the right is not affected by the measurement conducted on the left and could well still be a half-size lump, but your best guess as to what that configuration is should shift from half-sized lump to no lump.  Of course, the story changes if the particle was not found when the measurement was conducted on the left.  In that case, you should use  $\rho^R_{\Psi_{\psi_R}}$ to set your credences about what is going on within $R$ and expect something like a full-sized field lump in $R$.

Suppose that you find the particle in $L$ and that this measurement is to be followed quickly by a search for the particle within $R$.  Because of the entanglement between the detector and the field and the non-locality of the Bohmian guidance equation, the field within $R$ will act like it is being guided by $\Psi_{\psi_L}$, and thus there will be no particle detection in $R$.\footnote{This is similar to how in ordinary Bohmian mechanics for non-relativistic quantum mechanics, after a spin measurement is conducted on one of a pair of entangled particles in a spin singlet state, the other acts like it is guided by a wave packet with the opposite spin.  See \citet[pg.\ 164--165]{maudlinQM}; \citet[sec.\ 11.7]{barrett2020}.}  One way to see what is going on here is to return to figure \ref{peakfigures2}.  The actual configuration of the field and the measuring device will either be on the upper slice or the lower slice, and will be guided by the behavior of the wave functional in this part of the field-plus-apparatus configuration space.  If the particle was found in $L$, the lower slice in figure \ref{peakfigures2} can be ignored for the sake of predicting the field's future evolution (within $L$ or within $R$).

Here we have seen how a field-based Bohmian approach to quantum field theory can handle particle position measurements.  The story has its appeals, but it does involve non-locality, which might be seen as a significant disadvantage when deciding between Bohmian and many-worlds accounts.  However, the non-locality of Bohmian approaches is well-known and arguably unavoidable (given the combined EPR and Bell arguments).  Considering the objections that have been raised to the many-worlds interpretation, non-locality may be a cost worth paying.  The goal here is not to settle this larger debate, but just to understand the different wave-functional-based stories that might be told about position measurements.

\section{\raggedright Conclusion}

This article has focused on a single simple measurement scenario within quantum field theory to examine how particles go from being spread, over potentially vast distances, to being effectively localized within a small region.  Let us now step back and review the general picture that we have arrived at, within both many-worlds and Bohmian approaches.

Let us begin with many-worlds.  If the non-relativistic wave function of a particle is spread out in a certain way, then the square of its wave functional will be peaked at field configurations with a similar spread.  If you look for the particle in a certain region, there is a branching of worlds.  Taking a global view of branching, we have a separation into (i) a world where the particle is found, represented by a piece of the universal wave functional whose amplitude-squared is peaked at field configurations where the lumps in the field are largely confined to that region, and (ii) a world where the particle is not found, represented by a piece of the universal wave functional whose amplitude-squared is peaked at field configurations where the lumps lie outside the region.  Taking a local view of branching, that splitting only occurs in the vicinity of the measurement.  Distant regions do not immediately branch.  On either picture of branching, the reduced density matrix state of the distant region is not affected by the measurement, and there is no violation of locality.

In a Bohmian approach to quantum field theory that adds an actual field to the wave functional, if the non-relativistic wave function of a particle is spread out in a certain way, then the probability distribution over configurations of that actual field will be peaked at field configurations with a similar spread (while also assigning reasonable probability to field configurations that look quite different).  Thus, the most likely initial field configuration is one with a spread like that of the wave function.  If you look for the particle in a certain region and find it, you can update your probability distribution on that information and arrive at a distribution peaked at field configurations that are effectively localized within that region (and near-zero outside). If you look for the particle in a certain region and do not see it, you can update your probability distribution to a distribution peaked at field configurations that are near-zero within the region (and larger than you would have previously thought outside that region).  This learning from measurement does not itself violate locality, but later measurements to look for the particle elsewhere will depend on the result of the initial measurement (through the guidance equation) in a way that violates locality.

\vspace*{12 pt}
\noindent
\textbf{Acknowledgments}
Thank you to Jacob Barandes, Jeffrey Barrett, Alexander Blum, Eugene Chua, Xabier Oianguren-Asua, Ward Struyve, Roderich Tumulka, and the anonymous reviewers for helpful feedback and discussion.

\appendix

\section{Two Schr\"{o}dinger Equations}\label{schrodingerappendix}

The dynamics of non-relativistic quantum mechanics should be contained within the dynamics of relativistic quantum field theory.  To see that this is so, we must prove that (in the non-relativistic limit) you get the same evolution whether you work entirely within non-relativistic quantum mechanics or first translate the state into quantum field theory and then evolve the state there.  Put concisely, we must show that the Schr\"{o}dinger equation of non-relativistic quantum mechanics and the wave functional Schr\"{o}dinger equation agree in the non-relativistic limit.\footnote{This agreement is mentioned in \citet[pg.\ 54]{valentini1996}; \citet[sec.\ 3.4.3]{struyve2010}.}

Let us first do things relativistically. Suppose that the single-particle wave function $\psi(\vec{x},t)$ obeys the following first-order Klein-Gordon equation,\footnote{For more on this first-order Klein-Gordon equation, see \citet[pg.\ 56]{schweber1961}; \citet{fleming1999}; \citet[pg.\ 332--334, 359]{tumulka2022}; \citet[sec.\ 3.2]{chuasebens2026}.}
\begin{align}
i \frac{\partial}{\partial t} \psi(\vec{x},t)&= \sqrt{-\nabla^2+m^2} \psi(\vec{x},t)
\nonumber
\\
&= \int d^3 \vec{y} \frac{d^3 \vec{q}}{(2\pi)^3}e^{-i \vec{q}\cdot (\vec{x}-\vec{y}\,)}\sqrt{q^2+m^2} \psi(\vec{x},t)
\ ,
\label{firstorderKG}
\end{align}
which means that it is a solution to the ordinary second-order free Klein-Gordon equation composed entirely of positive frequency modes.  We can move from the time-dependent wave function $\psi(\vec{x},t)$ to the time-dependent wave functional $\Psi_{\psi}[\phi,t]$ if we extend \eqref{psitoPsi0} to apply at all times (an extension that will be revised in the upcoming non-relativistic analysis),
\begin{equation}
\Psi_{\psi}[\phi,t]\propto \int d^3 \vec{x}\ \psi(\vec{x},t)\hat{\phi}(\vec{x})\Psi_0[\phi]
\ .
\label{psitoPsitimeA}
\end{equation}
This state can be rewritten as
\begin{equation}
\Psi_{\psi}[\phi,t]\propto \int d^3 \vec{x}\ \psi(\vec{x},t)\int \frac{d^3 \vec{p}}{(2\pi)^3}\frac{1}{\sqrt{2 \omega_{\vec{p}}}}\hat{a}^{\dagger}(\vec{p}\,)e^{-i \vec{p}\cdot\vec{x}}\Psi_0[\phi]
\ ,
\label{psitoPsitimeB}
\end{equation}
using the standard expansion of the field operator $\hat{\phi}(\vec{x})$ in terms of creation operators for particles with particular momenta,
\begin{equation}
\hat{\phi}(\vec{x}) = \int \frac{d^3 \vec{p}}{(2\pi)^3}\frac{1}{\sqrt{2 \omega_{\vec{p}}}}\left(\hat{a}(\vec{p}\,)e^{i \vec{p}\cdot\vec{x}}+\hat{a}^{\dagger}(\vec{p}\,)e^{-i \vec{p}\cdot\vec{x}}\right)
\ ,
\label{fieldoperatorexpansion}
\end{equation}
where
\begin{equation}
\omega_{\vec{p}}=\sqrt{|\vec{p}\,|^2+m^2}
\ ,
\label{omega}
\end{equation}
and noting that the annihilation operators drop out when acting on the vacuum $\Psi_0[\phi]$.

To see whether the evolution of this single-particle wave functional \eqref{psitoPsitimeB} conforms to the wave functional Schr\"{o}dinger equation \eqref{KGschrodinger}, let us first write the Hamiltonian in terms of creation and annihilation operators as
\begin{equation}
\hat{H} = \int \frac{d^3 \vec{p}}{(2\pi)^3} \omega_{\vec{p}}\,\hat{a}^{\dagger}(\vec{p}\,)\hat{a}(\vec{p}\,)
\ ,
\label{Hamiltoniannormalordered}
\end{equation}
an expression that has been normal-ordered (an issue mentioned in footnote \ref{normalorderingfootnote}).\footnote{For this form of the Hamiltonian, see \citet[eq.\ 2.31]{peskinschroeder}; \citet[eq.\ 4.45]{greiner1996}.}  Using the commutation relation $[\hat{a}(\vec{p}\,),\hat{a}^{\dagger}(\vec{q}\,)]=(2\pi)^3\delta^3(\vec{p}-\vec{q})$, the wave functional Schr\"{o}dinger equation \eqref{KGschrodinger} becomes
\begin{align}
i \frac{\partial \Psi_{\psi}[\phi,t]}{\partial t} &= \hat{H}\Psi_{\psi}[\phi,t]
\nonumber
\\
\int d^3 \vec{x}\ i\frac{\partial}{\partial t}\psi(\vec{x},t)\hat{\phi}(\vec{x})\Psi_0[\phi]&= \int d^3 \vec{x}\ \psi(\vec{x},t)\int \frac{d^3 \vec{p}}{(2\pi)^3} \frac{\omega_{\vec{p}}}{\sqrt{2\omega_{\vec{p}}}}\,\hat{a}^{\dagger}(\vec{p}\,)e^{-i \vec{p}\cdot\vec{x}}\Psi_0[\phi]
\ ,
\label{KGschrodingercheck}
\end{align}
which is indeed satisfied if $\psi(\vec{x},t)$ obeys the first-order Klein-Gordon equation \eqref{firstorderKG}.

Let us now consider the non-relativistic time evolution.  Suppose that the single-particle wave function $\psi(\vec{x},t)$ evolves by the ordinary non-relativistic free Schr\"{o}dinger equation,
\begin{equation}
i \frac{\partial}{\partial t} \psi(\vec{x},t)=\frac{-1}{2 m}\nabla^2 \psi(\vec{x},t)
\ .
\label{SE}
\end{equation}
At any time, we can translate from wave function to wave functional via,
\begin{equation}
\Psi_{\psi}[\phi,t]= \sqrt{2 m}\, N_0 \int d^3 \vec{x}\ \psi(\vec{x},t)e^{- i m  t}\hat{\phi}(\vec{x})\Psi_0[\phi]
\ ,
\label{psitoPsitime}
\end{equation}
which generalizes \eqref{psitoPsi} and \eqref{psitoPsiNR} to apply at different times, including a time-dependent phase factor associated with the rest mass energy of the particle.\footnote{This kind of factor appears in derivations of (i) the non-relativistic Schr\"{o}dinger equation as a limit of the Klein-Gordon equation \citep[sec.\ 1.3]{greiner2000}, and (ii) the non-relativistic Pauli equation as a limit of the Dirac equation \citep[sec.\ 1.4]{bjorkendrell}.  This factor also appears in Tong's discussion as to how quantum field theory recovers non-relativistic quantum mechanics \citep[sec.\ 2.8]{tong}.} 

The right-hand side of the wave functional Schr\"{o}dinger equation, $\hat{H}\Psi_{\psi}[\phi,t]$, is as in \eqref{KGschrodingercheck}, with the normalization and the factor of $e^{- i m  t}$ factor from \eqref{psitoPsitime} inserted,
\begin{align}
\hat{H}\Psi_{\psi}[\phi,t]
&=\sqrt{2 m}\, N_0 \int d^3 \vec{x}\ \psi(\vec{x},t)e^{- i m  t}\int \frac{d^3 \vec{p}}{(2\pi)^3} \frac{\omega_{\vec{p}}}{\sqrt{2\omega_{\vec{p}}}}\,\hat{a}^{\dagger}(\vec{p}\,)e^{-i \vec{p}\cdot\vec{x}}\Psi_0[\phi]
\ ,
\label{schrodingercheck1}
\end{align}
In the non-relativistic limit, $\omega_{\vec{p}}$ can be replaced by $m + \frac{|\vec{p}\,|^2}{2m}$, yielding
\begin{align}
\hat{H}\Psi_{\psi}[\phi,t]
&=\sqrt{2 m}\, N_0 \int d^3 \vec{x}\ \psi(\vec{x},t)e^{- i m  t}\int \frac{d^3 \vec{p}}{(2\pi)^3} \frac{\frac{|\vec{p}\,|^2}{2m} + m}{\sqrt{2\omega_{\vec{p}}}}\,\hat{a}^{\dagger}(\vec{p}\,)e^{-i \vec{p}\cdot\vec{x}}\Psi_0[\phi]
\ ,
\label{schrodingercheck2}
\end{align}
Next we can calculate the left-hand side of the wave functional Schr\"{o}dinger equation,
\begin{align}
i \frac{\partial \Psi_{\psi}[\phi,t]}{\partial t} &=
\sqrt{2 m}\, N_0
\int d^3 \vec{x} \ i \frac{\partial}{\partial t} \left(\psi(\vec{x},t)e^{- i m  t}\right)\int\frac{d^3 \vec{p}}{(2\pi)^3} \frac{1}{\sqrt{2 \omega_{\vec{p}}}}\hat{a}^{\dagger}(\vec{p}\,)e^{-i \vec{p}\cdot\vec{x}}\Psi_0[\phi]
\nonumber
\\
&=
\sqrt{2 m}\, N_0
\int d^3 \vec{x} \left(\frac{-1}{2 m}\nabla^2+m\right) \psi(\vec{x},t)e^{- i m  t}\int\frac{d^3 \vec{p}}{(2\pi)^3} \frac{1}{\sqrt{2 \omega_{\vec{p}}}}\hat{a}^{\dagger}(\vec{p}\,)e^{-i \vec{p}\cdot\vec{x}}\Psi_0[\phi]
\nonumber
\\
 &=
\sqrt{2 m}\, N_0
\int d^3 \vec{x}\frac{d^3 \vec{p}}{(2\pi)^3} \left(\frac{|\vec{p}\,|^2}{2 m}+m\right)\psi(\vec{x},t)e^{- i m  t}\frac{1}{\sqrt{2 \omega_{\vec{p}}}}\hat{a}^{\dagger}(\vec{p}\,)e^{-i \vec{p}\cdot\vec{x}}\Psi_0[\phi]
\ ,
\label{schrodingercheck3}
\end{align}
using integration by parts to shift the action of $\nabla^2$.  The two sides of the wave functional Schr\"{o}dinger equation, \eqref{schrodingercheck2} and \eqref{schrodingercheck3}, are in agreement.

Thus, we see that if $\psi(\vec{x},t)$ evolves by the non-relativistic Schr\"{o}dinger equation, then (in the non-relativistic limit) $\Psi_{\psi}[\phi,t]$ will obey the wave functional Schr\"{o}dinger equation.  Because the sequence of wave functionals $\Psi_{\psi}[\phi,t]$ that you get by translating from $\psi(\vec{x},t)$ at each moment \eqref{psitoPsitime} obeys the wave functional Schr\"{o}dinger equation (in the non-relativistic limit), you will always arrive at the same state by either (i) first evolving the wave function $\psi(\vec{x},t)$ and then writing the result as a wave functional, or (ii) first writing $\psi(\vec{x},t)$ as a wave functional and then evolving it.

\section{\raggedright Complex Scalar Field Theory}\label{complexSFT}

In section \ref{WFsection}, we looked at how you can represent single-particle wave functions from non-relativistic quantum mechanics as wave functionals within a relativistic quantum field theory of a \emph{real} scalar field.  You could alternatively ask how such states might be represented within a relativistic quantum field theory of a \emph{complex} scalar field.\footnote{Complex scalar field wave functionals are discussed in \citet{kiefer1992}.}  One advantage of the complex scalar field is that it can be treated as a charged field, allowing us to potentially examine the behavior of charge during position measurements.  Electromagnetic interactions can be included by coupling the complex scalar field to the electromagnetic field, moving to scalar quantum electrodynamics.  Another advantage of working with a complex scalar field is that you get a closer match between the wave function and the field configurations about which the probability density is peaked (as we will see shortly).  The main text of the article focuses on real scalar field theory only because it is somewhat simpler, and suffices to illustrate the points being made.

In his lecture notes on quantum field theory, \citet[sec.\ 2.8]{tong} presents a brief account as to how non-relativistic quantum mechanics can be ``recovered'' from quantum field theory.  Tong first takes the non-relativistic limit of complex scalar quantum field theory, and then introduces states that correspond to single-particle wave functions (in a similar manner to section \ref{WFsection}, though he does not discuss wave functionals).  He explains his focus on the complex scalar field as follows: ``There is no non-relativistic limit of a real scalar field. In the relativistic theory, the particles are their own anti-particles, and there can be no way to construct a multi-particle theory that conserves particle number.''  His worry seems to be that the kind of local interactions that you might naturally add to a free relativistic quantum field theory of the real scalar field would not yield particle-number-preserving interactions in the non-relativistic limit.  For our purposes in this article, this worry did not arise as we focused on the free evolution \eqref{KGschrodinger} and interaction with a simple, idealized measuring device \eqref{idealmeasurement}.

Let us now see how things change from section \ref{WFsection} if we are working with a complex scalar field instead of a real scalar field.  The wave functional can be treated as taking the scalar field $\phi$ and its complex conjugate $\phi^*$ as separate inputs: $\Psi[\phi,\phi^*]$.  The ground state wave functional \eqref{Psi0} becomes (\citealp[pg.\ 35]{huang1998}):
\begin{align}
\Psi_0[\phi,\phi^*]&=N_0 \exp\! \left[ -\frac{1}{2} \int d^3 \vec{x}\ \phi^*(\vec{x}) \sqrt{-\nabla^2 + m^2} \phi(\vec{x}) \right]
\ .
\label{Psi0C}
\end{align}
Taking the non-relativistic limit and ignoring high-frequency modes, this simplifies too,
\begin{align}
\Psi_0[\phi,\phi^*]&=N_0 \exp\! \left[ -\frac{m}{2} \int d^3 \vec{x}\ |\phi(\vec{x})|^2 \right]
\ ,
\label{Psi0NRC}
\end{align}
as in \eqref{Psi0NR}.  Acting on the vacuum state with $\hat{\phi}^{\dagger}(\vec{x})$ might be interpreted as creating a particle at $\vec{x}$.  We can superpose such states weighted by the non-relativistic quantum wave function $\psi(\vec{x})$ to get a single-particle state like \eqref{psitoPsi}:
\begin{align}
\Psi_{\psi}[\phi,\phi^*]&\propto \int d^3 \vec{x}\ \psi(\vec{x})\hat{\phi}^{\dagger}(\vec{x})\Psi_0[\phi,\phi^*] = \alpha_{\psi}[\phi,\phi^*] \Psi_0[\phi,\phi^*]
\ ,
\label{psitoPsiC}
\end{align}
where \begin{equation}
\alpha_{\psi}[\phi,\phi^*]= \int d^3 \vec{x}\ \psi(\vec{x})\phi^*(\vec{x})
\ .
\label{alphaC}
\end{equation}
This wave functional squares to give a probability density that has peaks at $\phi (\vec{x})=\pm\frac{\psi(\vec{x})}{\sqrt{m}}$ for any $\psi(\vec{x})$ (not only when $\psi(\vec{x})$ is real, as in section \ref{WFsection}).  These peaks can be found by demanding that
\begin{align}
\frac{\delta |\Psi_{\psi}[\phi,\phi^*]|^2}{\delta \phi(\vec{x})}&=0 \quad \mbox{and} \quad \frac{\delta |\Psi_{\psi}[\phi,\phi^*]|^2}{\delta \phi^*(\vec{x})}=0
\ .
\end{align}
These conditions that are satisfied when $\alpha_{\psi}[\phi,\phi^*]=0$ (minima) and when $\phi (\vec{x})=\pm\frac{\psi(\vec{x})}{\sqrt{m}}$ (maxima).

The free classical complex scalar field is traditionally assigned a charge density\footnote{See \citet[pg.\ 506]{baym1969}; \citet[pg.\ 8, 42]{greiner2000}.} of
\begin{equation}
\rho= \frac{i q}{2 m} \left(\phi^*\frac{\partial \phi}{\partial t}- \phi\frac{\partial \phi^*}{\partial t}\right)
\ ,
\label{Cchargedensity}
\end{equation}
where $q$ is the charge associated with the particle.  (This charge density gains an extra term when you turn on electromagnetic interactions.)  Because this charge density features time derivatives, we cannot just look at a field configuration at a moment and see where the charge is located.  This makes it hard to look at a probability distribution over field configurations (generated from a wave functional) and understand it as telling you something about how the charge is likely to be distributed.  That is a barrier to analyzing the behavior of charge in measurement scenarios.

The situation here can be contrasted with the Dirac spinor field for the electron, which has a standard charge density of $-e\psi^{\dagger}\psi$ that depends only on the field configuration at a moment.  There is an alternative way of writing the charge density of the Dirac field that features time derivatives and resembles the charge density of the complex scalar field: the Gordon decomposition of the charge density \citep[pg.\ 556]{baym1969}.  That suggests that there should be a way to rewrite the charge density of the complex scalar field without time derivatives.  The second-order nature of the Klein-Gordon equation stops us from simply using it directly to replace the time derivatives that appear in \eqref{Cchargedensity}.  However, there is a way to divide the field into two components and arrive at a first-order ``Schr\"{o}dinger formulation'' of the Klein-Gordon equation where the field's charge density closely resembles the standard charge density for the Dirac field and contains no time derivatives (\citealp[pg.\ 508]{baym1969}; \citealp[pg.\ 23]{greiner2000}).  That formulation could potentially be used to study the behavior of charge in measurement scenarios.

\section{Peaks in the Probability Density for a Region}\label{peakappendix}

Let us explicitly calculate the peaks for the probability density over field configurations within $R$ derived from $\Psi_{\psi_{LR}}[\phi]$ \eqref{psitoPsiLR}, given by the diagonal elements of the reduced density matrix state of $R$ \eqref{fieldRDMdiag}:
\begin{align}
p(\phi^R)&=\rho^R[\phi^R;\phi^R]=\int\mathcal{D} \phi^{\bar{R}}|\Psi_{\psi_{LR}}[\phi]|^2
\nonumber
\\
&=2m N_0^2 \int\mathcal{D} \phi^{\bar{R}}\left|\int d^3 \vec{x}\ \psi_{LR}(\vec{x})\phi(\vec{x})\right|^2\exp\! \left[ -m \int d^3 \vec{y}\ \phi^2(\vec{y}) \right]
\ .
\label{RDMpeak1}
\end{align}
Because $\psi_{LR}(\vec{x})$ is an equal superposition of $\psi_{L}(\vec{x})$ and $\psi_{R}(\vec{x})$, and each of these components is essentially zero either inside or outside of $R$, we can write this as
\begin{align}
p(\phi^R)&=m N_0^2\int\mathcal{D} \phi^{\bar{R}}\Bigg\{
\left|\int^{R}\!d^3 \vec{x}\ \psi_{R}(\vec{x})\phi^R(\vec{x})\right|^2
\nonumber
\\
&\quad\quad+\int^{R}\!d^3 \vec{x}\ \psi_{R}(\vec{x})\phi^R(\vec{x})\int^{\bar{R}}\!d^3 \vec{x}'\ \psi^*_{L}(\vec{x}')\phi^{\bar{R}}(\vec{x}')
\nonumber
\\
&\quad\quad
+\int^{\bar{R}}\!d^3 \vec{x}\ \psi_{L}(\vec{x})\phi^{\bar{R}}(\vec{x})\int^{R}\!d^3 \vec{x}'\ \psi^*_{R}(\vec{x}')\phi^R(\vec{x}')
\nonumber
\\
&\quad\quad+\left|\int^{\bar{R}}\!d^3 \vec{x}\ \psi_{L}(\vec{x})\phi^{\bar{R}}(\vec{x})\right|^2
\Bigg\}
\exp\! \left[ -m \int d^3 \vec{y}\ \phi^2(\vec{y}) \right]
\nonumber
\\
&=m N_0^2\int\mathcal{D} \phi^{\bar{R}}\Bigg\{
\left|\int^{R}\!d^3 \vec{x}\ \psi_{R}(\vec{x})\phi^R(\vec{x})\right|^2+\left|\int^{\bar{R}}\!d^3 \vec{x}\ \psi_{L}(\vec{x})\phi^{\bar{R}}(\vec{x})\right|^2
\Bigg\}
\nonumber
\\
&\quad\quad\times
\exp\! \left[ -m \int d^3 \vec{y}\ \phi^2(\vec{y}) \right]
\label{RDMpeak2}
\end{align}
The cross terms vanish because $\phi^{\bar{R}}(\vec{x})$ times the ground state is odd in $\phi^{\bar{R}}(\vec{x})$, and thus when you take the integral over the field values at $\vec{x}\in \bar{R}$ you get zero.  Rewriting the exponential on the right as the product of an exponential for the field values within $R$ and an exponential for the field values outside gives
\begin{align}
p(\phi^R)&=m N_0^2\Bigg\{
\left|\int^{R}\!d^3 \vec{x}\ \psi_{R}(\vec{x})\phi^R(\vec{x})\right|^2 \int\mathcal{D} \phi^{\bar{R}}\exp\! \left[ -m \int^{\bar{R}}\!d^3 \vec{y}\,'\ \phi^{\bar{R}^{\mbox{\scriptsize{$2$}}}}(\vec{y}\,') \right]
\nonumber
\\
&\quad\quad+\int^{\bar{R}}\!d^3 \vec{x}\ |\psi_{L}(\vec{x})|^2 \int\mathcal{D} \phi^{\bar{R}} \ \phi^{\bar{R}^{\mbox{\scriptsize{$2$}}}}(\vec{x})
\exp\! \left[ -m \int^{\bar{R}}\!d^3 \vec{y}\,'\ \phi^{\bar{R}^{\mbox{\scriptsize{$2$}}}}(\vec{y}\,') \right]
\Bigg\}
\nonumber
\\
&\quad\quad
\times
\exp\! \left[ -m \int^{R}\! d^3 \vec{y}\ \phi^{R^{\mbox{\scriptsize{$2$}}}}(\vec{y}) \right]
\ ,
\label{RDMpeak3}
\end{align}
where the integral over field configurations of $\bar{R}$ has been brought over to the right, noting that the integral $ \int\mathcal{D} \phi^{\bar{R}} \ \phi^{\bar{R}}(\vec{x})\phi^{\bar{R}}(\vec{x}')\exp\! \left[ -m \int^{\bar{R}}\!d^3 \vec{y}\,'\ \phi^{\bar{R}^{\mbox{\scriptsize{$2$}}}}(\vec{y}\,') \right]$ is zero unless $\vec{x}=\vec{x}'$ (allowing us to just keep the $\phi^{\bar{R}^{\mbox{\scriptsize{$2$}}}}(\vec{x})$ contribution included above).  The integrals over field configurations of $\bar{R}$ in \eqref{RDMpeak3} yield
\begin{align}
\int\mathcal{D} \phi^{\bar{R}}\exp\! \left[ -m \int^{\bar{R}}\!d^3 \vec{y}\,'\ \phi^{\bar{R}^{\mbox{\scriptsize{$2$}}}}(\vec{y}\,') \right] &= \prod_{\vec{x}\in \bar{R}}\sqrt{\frac{\pi}{m}}
\nonumber
\\
\int\mathcal{D} \phi^{\bar{R}} \ \phi^{\bar{R}^{\mbox{\scriptsize{$2$}}}}(\vec{x}) \exp\! \left[ -m \int^{\bar{R}}\!d^3 \vec{y}\,'\ \phi^{\bar{R}^{\mbox{\scriptsize{$2$}}}}(\vec{y}\,') \right] &= \frac{1}{2m} \prod_{\vec{x}\in \bar{R}}\sqrt{\frac{\pi}{m}}
\ .
\label{RDMpeak4}
\end{align}
Putting these results into \eqref{RDMpeak3}, combining them with the explicit expression for $N_0$ in \eqref{N0}, and using the fact that $\int^{\bar{R}}\!d^3 \vec{x}\ |\psi_{L}(\vec{x})|^2$ is essentially 1, gives
\begin{align}
p(\phi^R)&=\left(\prod_{\vec{x}\in R}\sqrt{\frac{m}{\pi}}\right)\Bigg\{m
\left|\int^{R}\!d^3 \vec{x}\ \psi_{R}(\vec{x})\phi^R(\vec{x})\right|^2 + \frac{1}{2} \Bigg\}
\nonumber
\\
&\quad\quad
\times
\exp\! \left[ -m \int^{R}\! d^3 \vec{y}\ \phi^{R^{\mbox{\scriptsize{$2$}}}}(\vec{y}) \right]
\ .
\label{RDMpeak5}
\end{align}

Now, we are ready to take a functional derivative to find the peaks of this probability density, where
\begin{equation}
\frac{\delta p(\phi^R)}{\delta \phi^R(\vec{z})}=0
\end{equation}
for all points $\vec{z}$ within $R$.  Inserting \eqref{RDMpeak5}, this becomes
\begin{align}
&m\psi_{R}(\vec{z}) \int^{R}\!d^3 \vec{x}\ \psi^*_{R}(\vec{x})\phi^R(\vec{x})
+m\psi^*_{R}(\vec{z}) \int^{R}\!d^3 \vec{x}\ \psi_{R}(\vec{x})\phi^R(\vec{x})
\nonumber
\\
&\quad\quad-2m^2 \phi^R(\vec{z}) \left|\int^{R}\!d^3 \vec{x}\ \psi_{R}(\vec{x})\phi^R(\vec{x})\right|^2
-m \phi^R(\vec{z})=0
\ .
\label{RDMpeak6}
\end{align}
One field configuration that satisfies this equation is $\phi^R(\vec{z})=0$ (for all points $\vec{z}$ within $R$).  To help us determine whether $\phi^R(\vec{z})=0$ is a minima, maxima, or saddle point, note that, by \eqref{RDMpeak5}, the probability density at this field configuration is 
\begin{equation}
p(\phi^R(\vec{z})=0)=\frac{1}{2}\left(\prod_{\vec{x}\in R}\sqrt{\frac{m}{\pi}}\right)\ ,
\label{RDMpeak7}
\end{equation}
a probability density that is non-zero but also, as we will see, non-maximal (as occurs for the zero field value in the bottom-right plot of figure \ref{peakfigures}).  Informed by \eqref{realpeaks}, let us guess that there are peaks at $\phi^R(\vec{z}) =\pm\frac{\psi_R(\vec{z})}{\sqrt{2 m}}$.  Plugging these guesses into \eqref{RDMpeak6} (noting that $\psi_{R}(\vec{x})$ is real), each indeed satisfies the equation.  The probability density assigned by \eqref{RDMpeak5} to $\phi^R(\vec{z}) =\pm\frac{\psi_R(\vec{z})}{\sqrt{2 m}}$ is
\begin{equation}
p\left(\phi^R(\vec{z})=\pm\frac{\psi_R(\vec{z})}{\sqrt{2 m}}\right)=e^{-\frac{1}{2}}\left(\prod_{\vec{x}\in R}\sqrt{\frac{m}{\pi}}\right) \approx 0.61 \left(\prod_{\vec{x}\in R}\sqrt{\frac{m}{\pi}}\right)
\ ,
\label{RDMpeak8}
\end{equation}
which is higher than the probability density assigned to $\phi^R(\vec{z})=0$.  This suggests\footnote{This is not yet a rigorous proof, as we have not ruled out the possibility of another field configuration satisfying \eqref{RDMpeak6} for which $p(\phi^R(\vec{z}))$ is higher than \eqref{RDMpeak8}.  Figure \ref{peakfigures} makes this possibility seem implausible.} that $\phi^R(\vec{z}) =\pm\frac{\psi_R(\vec{z})}{\sqrt{2 m}}$ are the peaks of the probability distribution.

\end{document}